\documentclass{elsarticle}
\journal{Science of Computer Programming}

\usepackage{isabelle,isabellesym}
\isabellestyle{it}

\renewcommand{\isachardoublequoteopen}{}
\renewcommand{\isachardoublequoteclose}{}

\newcommand{\isahskip}{\hskip 3.3ex}
\newcommand{\isastartskip}{\vskip 1ex plus 1ex minus 0.5ex\noindent}
\newcommand{\isaendskip}{\vskip 1ex plus 1ex minus 0.5ex}

\newenvironment{isatabular}[1]{\isastartskip\isahskip\begin{tabular}{#1}}{\end{tabular}\isaendskip}

\renewcommand{\isacommand}[1]{{\small\isakeyword{#1}}}

\renewenvironment{isabelle}{\begin{isabellebody}}{\end{isabellebody}}

\usepackage{stmaryrd}

\usepackage{longervars} 

\usepackage{amsmath,amssymb,amsthm}
\theoremstyle{definition}
\newtheorem{definition}{Definition}
\newtheorem{lemma}{Lemma}
\newtheorem{theorem}{Theorem}

\usepackage{enumerate,latexsym,xcolor}

\usepackage[colorlinks=true]{hyperref}

\usepackage{mathpartir}
\newcommand{\IsabBraces}[1]{{\isacharbraceleft}{\kern0pt}#1{\isacharbraceright}{\kern0pt}}

\usepackage{listings}
\lstdefinestyle{mystyle}{
  language=C,
  basicstyle=\ttfamily\footnotesize,
  numbers=left
}
\usepackage{tikz}
\usetikzlibrary{positioning,quotes}

\usepackage{geometry}

\newcommand{\Assert}  [1] {{\color{blue} \{#1\} }}
\newcommand{\AssertL} [1] {{\color{blue} \{#1   }}
\newcommand{\AssertM} [1] {{\color{blue}   #1   }}
\newcommand{\AssertR} [1] {{\color{blue}   #1\} }}

\newcommand{\labelsec} [1]    {\label{sec:#1}}
\newcommand  {\refsec} [1] {Section~\ref{sec:#1}}
\newcommand{\labeldef} [1]    {\label{def:#1}}
\newcommand  {\refdef} [1] {Definition~\ref{def:#1}}
\newcommand{\labelthm} [1]    {\label{thm:#1}}
\newcommand  {\refthm} [1] {Theorem~\ref{thm:#1}}
\newcommand  {\refeqn} [1] {~(\ref{#1})}
\newcommand{\labelfig} [1]    {\label{fig:#1}}
\newcommand  {\reffig} [1] {Figure~\ref{fig:#1}}
\newcommand  {\reffiglong} [1] {Figure~\ref{fig:#1}}

\newcommand{\labelsect}{\labelsec}
\newcommand{\refsect}{\refsec}

\newcommand{\tw}[1]{\texttt{#1}}
\newcommand{\twb}[1]{\textbf{\texttt{#1}}}
\newcommand{\acquire}{\tw{acquire}}
\newcommand{\release}{\tw{release}}
\newcommand{\Skip}{\tw{skip}}
\newcommand{\While}[2]{\twb{while~} #1 \twb{~do~} #2 \twb{~od}}
\newcommand{\WhileA}[1]{\twb{while~} #1 \twb{~do~}}

\newcommand{\IfThen}[2]{\twb{if~} #1 \twb{~then~} #2}

\newcommand{\rgquint}[5]{\{#1,#2\}~#3~\{#4,#5\}}

\newcommand{\delim}{\text{-}}

\newcommand{\Rely}{\mathbf{rely}}
\newcommand{\Guar}{\mathbf{guar}}
\newcommand{\Inv}{\mathbf{inv}}

\newcommand{\prefixbefore}[2]{prefix{\delim}before\ #1\ #2}
\newcommand{\suffixafter}[2]{suffix{\delim}after\ #1\ #2}
\newcommand{\forothers}[2]{for{\delim}others\ #1\ #2}
\newcommand{\athead}[2]{at{\delim}head\ #1\ #2}

\newcommand{\predsat}{pred{\delim}sat}
\newcommand{\predsati}[2]{\predsat\ #1\ i\ (\lambda\ h.\ #2)}
\newcommand{\knowssucc}{knows{\delim}succ}
\newcommand{\knowssucci}{knows{\delim}succ\ i}
\newcommand{\casResult}{aux{\delim}cas{\delim}result}

\newcommand{\auxqueue}{aux{\delim}queue}
\newcommand{\nextnode}{next{\delim}node}

\newcommand{\isatype}[1]{{\isacharprime}#1}
\newcommand{\deq}{~{\widehat=}~}
\newcommand{\concat}{\mathbin{@}}
\newcommand{\fcomp}{\isa{{\isasymcirc}{\isachargreater}}}

\begin{document}

\begin{frontmatter}

\title{Rely-Guarantee Verification of Queue Locks\\
with Proof Support in Isabelle/HOL}

\author[anu]{Roger C. Su\corref{cor}}
\ead{roger.su@unsw.edu.au, roger.c.su@proton.me}
\cortext[cor]{Corresponding author. 
Now at the University of New South Wales (Sydney, Australia).}

\author[anu]{Peter H\"ofner}

\author[dstg,uq]{Robert J. Colvin}

\author[uq]{Scott Heiner}

\affiliation[anu]{
  organization = {School of Computing, Australian National University},
  city = {Canberra},
  country={Australia}
}

\affiliation[dstg]{
  organization = {Defence Science and Technology Group},
  city = {Brisbane},
  country={Australia}
}

\affiliation[uq]{
  organization = {School of Electrical Engineering and Computer Science, University of Queensland},
  city = {Brisbane},
  country={Australia}
}

\begin{abstract}
We present an extension to Isabelle/HOL's built-in rely-guarantee library, used here to verify a hierarchy of queue locks. 
The extension incorporates recent Isabelle features to enable flexible syntax, assertion annotations, and tactics for both automated and structured proofs. 
Together, these afford an elegant top-down specification style, which we demonstrate on a hierarchy of locks ranging from an Abstract Queue Lock down to the more concrete Ticket Lock, Circular Buffer Lock, and MCS Lock.
\end{abstract}


\end{frontmatter}



\section{Introduction}

Concurrent systems are deeply embedded in modern society, encompassing many safety-critical systems, such as automotive, aviation, and medical devices. 
Reasoning about these systems is challenging, especially when accounting for interference between the individual \emph{threads} that share resources and information.

Rely-guarantee (RG) reasoning, first developed by Jones~\cite{Jones-RG2}, provides a formal, compositional framework for reasoning about such interference. 
Each thread \emph{guarantees} a certain behaviour, but only under the assumption that it can \emph{rely} on its \emph{environment} (i.e.\ all other threads) to maintain an acceptable level of interference. 
The rely and guarantee conditions form a contract, allowing a large, complex system to be decomposed into smaller components.
One can then reason about each component separately, through the component's own rely-guarantee contract.

RG reasoning is based on Hoare triples, which feature a precondition, a command, and a postcondition. 
It augments the precondition with a rely condition, and the postcondition with a guarantee condition, resulting in a \emph{quintuple}.
A formulation of RG was mechanised in Isabelle/HOL by Prensa Nieto~\cite{RGinIsabelle}.
Since then, Isabelle/HOL~\cite{IsabelleHOL} has advanced considerably, including the introduction of the automation tool Sledgehammer~\cite{sledgehammer} and the tactic language Eisbach~\cite{Eisbach}.

We modernise and enhance the built-in RG library~\cite{RGinIsabelle} of Isabelle/HOL. 
To support understandable and maintainable specifications, we develop flexible syntax supporting both the \emph{quintuple style} and the \emph{VDM keyword style} of RG specification. 
Our framework additionally allows a \emph{data invariant} to be factored out, avoiding its repetition across the quintuple specification.
Additionally, we extend the command syntax to include embedded \emph{annotations} (i.e.\ \emph{assertions}).
We develop new tactics supporting both automated and structured proof styles, exploiting annotations to discharge many trivial side conditions. 
Collectively, these contributions make specifications and proofs easier to develop and maintain.

The syntax and tactics have been applied to a variety of case studies, including the examples in the built-in Isabelle library, as well as a hierarchy of queue locks.
In the former, our contributions substantially simplify the proofs, improve their readability, and hence maintainability. 

This is an extended version of our earlier paper presented at the VSTTE conference~\cite{VSTTE}.
Here we add more details, and present the new material on the MCS Lock's specification and proof.

Our Isabelle/HOL source files are publicly available on the Archive of Formal Proofs (AFP). Our first AFP entry~\cite{AFP-entry} contains the RG library extensions, the Abstract Queue Lock, Ticket Lock, and Circular Buffer Lock. 
Our second AFP entry~\cite{AFP-entry-2} contains the material on the MCS Lock; it also includes the verification of the CLH Lock, which has been published separately~\cite{CLH-seL4-verif-24}.

\paragraph{Outline}
\refsect{isabelle} sets up the notation and recalls the relevant background on Isabelle/HOL.
\refsect{rely-guarantee} then covers the basics of RG reasoning and presents our syntax extensions.
\refsect{infRulesTactics} introduces the enhanced RG inference rules and our tactics.

\refsec{abstract-queue-lock} specifies and verifies the Abstract Queue Lock, which is then refined to the Ticket Lock (\refsec{ticket-lock}), Circular Buffer Lock (\refsec{array-queue-lock}), and MCS Lock (\refsec{background-mcs}).
\refsect{conclusion} concludes with some directions for future work.

\section{Related Work}

\paragraph{Mechanised Rely-Guarantee}
We are not aware of any work that builds on Isabelle/HOL's built-in RG library~\cite{RGinIsabelle}, except for our earlier work~\cite{CLH-seL4-verif-24}, which motivated us to extend the library more systematically.

CSimpl~\cite{CSimpl} and CSim2~\cite{CSim2} are RG verification frameworks in Isabelle/HOL.
They derive from the sequential-programming framework Simpl~\cite{Simpl-AFP}, which supports exception-handling and aborting behaviour, among others.
These extra functionalities come at a cost of high complexity in the logic.
In many verification cases (such as the ones presented in this paper), the programs of interest do not involve these extra functionalities, 
and are thus better suited to a more lightweight framework.
Compared to those works, our framework also supports command annotations, which contribute to better usability. 
(Simpl has also been extended with concurrency, resulting in the Complx~\cite{Complx} language and framework; Complx, however, does not use RG reasoning.)

RG has been mechanised in Rocq (formerly Coq) by Zakowski et al.~\cite{Zakowski-GarbageCollector}, who based the logic on an intermediate representation language, and employed it to verify a concurrent garbage collector.
We chose to use Isabelle/HOL in order to leverage its automated tools (e.g.\ Sledgehammer) and its structured proof language.
Another formulation of RG is the algebraic style of Hayes et al.~\cite{hayes16rely,SemanticsSRA}, where relies, guarantees, preconditions, postconditions, and commands are all elements of an algebra.
This style of RG, however, is not yet ready for practical applications, as its foundations are still being updated recently~\cite{hayesmeinickenaso24}.

\paragraph{Locks}
The background and history of locks are widely discussed in the literature (e.g.,~\cite{book_HSLS,raynal-taubenfeld-22}),
and there have been works that use various logics and tools to verify different locks. For example, 
the Bakery Algorithm was verified with PVS~\cite{Hesselink-PVS-Bakery}, 
the MCS Lock was verified using the `certified concurrent abstraction layers' methodology~\cite{MCS-CertiKOS}, 
and the CLH Lock was verified with custom-built program logics~\cite{CLH-starling,CLH-ghost}.
In comparison, we verify locks with the rely-guarantee logic in Isabelle/HOL, and thus demonstrate another technique for concurrency verification. 
Moreover, we present the locks hierarchically from abstract to concrete, showing how our methodology can be applied to other locks and even other concurrent data structures.


\section{Notation and Isabelle/HOL}
\labelsect{isabelle}

The definitions and theorems in this paper are formalised in the interactive proof assistant Isabelle/HOL~\cite{IsabelleHOL}. 
While Isabelle/HOL statements are unambiguous and precise, they are occasionally not the most readable notation. 
In this paper, we adopt certain notational simplifications relative to our Isabelle/HOL developments. 
This section recalls the relevant background on Isabelle/HOL and describes these simplifications.

In Isabelle/HOL, common types include the natural numbers (\isa{nat}) and Booleans (\isa{bool}).

Type-variables are prefixed with apostrophes (e.g.\ \isa{{\isacharprime}{\kern0pt}a}).
Functions from type ${\isacharprime}a$ to type ${\isacharprime}b$ have type ${\isacharprime}a \Rightarrow {\isacharprime}b$.
We write $f\ x$ for the application of function $f$ to $x$.

The symbol \fcomp\ denotes \emph{forward function-composition}:
$(f\ \fcomp\ g)\ x$ means $g\ (f\ x)$.

New types can be defined using the keywords
\isa{\isacommand{type{\isacharunderscore}{\kern0pt}synonym}} and \isa{\isacommand{datatype}}.
When specifying locks, we identify individual threads
using the new type \isa{thread{\isacharunderscore}{\kern0pt}id}, which we define as:
\isa{\isacommand{type{\isacharunderscore}{\kern0pt}synonym}\ thread{\isacharunderscore}{\kern0pt}id\ {\isacharequal}{\kern0pt}\ nat}.

For parametric types, the type parameters are written \emph{before} the type constructors.
In particular, \isa{{\isacharprime}{\kern0pt}a\ list} denotes the type of lists whose elements are of type \isa{{\isacharprime}a}.
Other common parametric types include
sets (\isa{{\isacharprime}{\kern0pt}a\ set}), 
relations (\isa{\isacommand{type{\isacharunderscore}{\kern0pt}synonym}\ {\isacharprime}{\kern0pt}a\ rel\ {\isacharequal}{\kern0pt}\ {\isachardoublequoteopen}{\isacharparenleft}{\kern0pt}{\isacharprime}{\kern0pt}a\ {\isasymtimes}\ {\isacharprime}{\kern0pt}a{\isacharparenright}{\kern0pt}\ set{\isachardoublequoteclose}}), and
the option-type
(\isa{\isacommand{datatype}\ {\isacharprime}{\kern0pt}a\ option\ {\isacharequal}{\kern0pt}\ None\ {\isacharbar}{\kern0pt}\ Some\ {\isacharprime}{\kern0pt}a}).

Furthermore, we make use of the following notation, some built-in and some custom-defined:
\begin{itemize}
  \item $[\,]$ denotes the empty list.
  \item $hd~xs$: the head of the list $xs$ (its first element).
  \item $tl~xs$: the tail of $xs$ (the same list excluding the head).
  \item $xs~@~ys$: the concatenation of the lists $xs$ and $ys$.
  \item $x \in xs$ means that $x$ occurs in the list $xs$.\footnote{In Isabelle/HOL, we must turn the list $xs$ into a set, i.e. write $x \in set\ xs$, which we simplify in this paper.}
  \item $at{\delim}head\ x\ xs$ means that $x \in xs \land x = hd\ xs$.\footnote{Both conjuncts are needed because $hd$ is a partial function.}
  \item $sublist\ xs\ ys$ is true if and only if $xs$ occurs in $ys$ as a consecutive sublist.
\end{itemize}

\paragraph{Records}
\labelsect{isabelle-records}

Types with multiple fields are introduced using the keyword \isa{\isacommand{record}}, which we use throughout this paper to model the states of concurrent programs. 
For example, the state of the Abstract Queue Lock is defined as:

\vspace{-2mm}
\begin{isabelle}%
\ \isanewline
\ \isacommand{record}\ queue{\isacharunderscore}{\kern0pt}lock\ {\isacharequal}{\kern0pt}\ queue\ {\isacharcolon}{\kern0pt}{\isacharcolon}{\kern0pt}\ {\isachardoublequoteopen}thread{\isacharunderscore}{\kern0pt}id\ list{\isachardoublequoteclose}\isanewline
\ %
\end{isabelle}
\vspace{-2mm}

\noindent

This definition introduces a new type \isa{queue{\isacharunderscore}{\kern0pt}lock} with a single field \isa{queue}, corresponding to a function of type \isa{queue{\isacharunderscore}{\kern0pt}lock\ {\isasymRightarrow}\ thread{\isacharunderscore}{\kern0pt}id\ list}. 

The built-in RG library additionally defines two specialised set-builder notations for use with records; in this paper, however, we omit these syntactic details in the interest of readability.

The built-in RG library additionally defines two specialised set-builder notations for records.
In this paper, however, we omits these syntactic details to improve readability.

(1) The acute symbol (\!{\isasymacute}\,) abbreviates certain function applications in a
set-builder expression.
For example, \isa{{\isasymlbrace}\ distinct\ {\isasymacute}queue\ {\isasymand}\ length\ {\isasymacute}queue\ {\isacharless}{\kern0pt}\ {\isadigit{5}}\ {\isasymrbrace}} is
equivalent to 
\isa{{\isacharbraceleft}x{\isachardot}\ distinct\ {\isacharparenleft}queue\ x{\isacharparenright}\ {\isasymand}\ length\ {\isacharparenleft}queue\ x{\isacharparenright}\ {\isacharless}\ {\isadigit{5}}{\isacharbraceright}}.

Later in the paper, we simply write such a set as the formula $distinct\ queue \land length\ queue < 5$.

Recall that fields of a record type are simply functions on the record type.
Hence, this notation works not only for fields, but also for any function on record types.
Moreover, there can be multiple different functions prefixed by the
acute symbol within one pair of double braces.

(2) For set-builder expressions describing relations, the symbols
\textordmasculine\ and \textordfeminine\
denote variables of the pre-state (the \emph{old}-state) and the post-state (the \emph{after}-state).
For example, the following two expressions are equivalent:

\vspace{-3mm}

\begin{isabelle}%
\isanewline
\ \ {\isasymlbrace}\ length\ {\isasymordmasculine}queue\ {\isacharless}{\kern0pt}\ length\ {\isasymordfeminine}queue\ {\isasymrbrace}\isanewline
\ \ {\isacharbraceleft}{\kern0pt}\ {\isacharparenleft}{\kern0pt}x{\isadigit{1}}{\isacharcomma}{\kern0pt}\ x{\isadigit{2}}{\isacharparenright}{\kern0pt}{\isachardot}{\kern0pt}\ length\ {\isacharparenleft}{\kern0pt}queue\ x{\isadigit{1}}{\isacharparenright}{\kern0pt}\ {\isacharless}{\kern0pt}\ length\ {\isacharparenleft}{\kern0pt}queue\ x{\isadigit{2}}{\isacharparenright}{\kern0pt}\ {\isacharbraceright}{\kern0pt}\isanewline
\end{isabelle}

\vspace{-3mm}

\noindent
This notation, \isa{{\isasymordmasculine}x} and \isa{{\isasymordfeminine}x}, corresponds to the standard RG-notation $\isa{x}$ and $\isa{x}'$.
Hence, in this paper we write the example relation above as
$length\ queue < length\ queue'$.


\section{Rely-Guarantee Reasoning}
\labelsect{rely-guarantee}

Developed by Jones~\cite{Jones-RG2}, the rely-guarantee (RG) reasoning paradigm augments a Hoare triple with a \emph{rely} condition and a \emph{guarantee} condition, both of which are relations on states describing the permitted interactions between a thread and its \emph{environment} (i.e.\ all other threads running in parallel).
A thread requires every environment step to satisfy its rely, and in return guarantees that each of its own steps upholds the guarantee.

A basic sentence in RG is a quintuple $\rgquint{P}{R}{C}{G}{Q}$, 
which consists of
a {precondition}  \isa{P} (a set of states),
a {rely}          \isa{R} (a relation on states),
a {program}       \isa{C},
a {guarantee}     \isa{G} (a relation on states), and
a {postcondition} \isa{Q} (a set of states).
If \isa{c} starts in a state satisfying \isa{P}
and each step of the environment satisfies \isa{R},
then \isa{c} will finish in a state satisfying \isa{Q},
with each transition satisfying \isa{G}.
Collectively, \isa{P}, \isa{R}, \isa{G}, and \isa{Q} are
called the \emph{specification components}.

In the original library~\cite{RGinIsabelle}, an RG sentence is 
written as 
\[
	\isa{{\isasymturnstile}\ c\ sat\ {\isacharbrackleft}P{\isacharcomma}\ R{\isacharcomma}\ G{\isacharcomma}\ Q{\isacharbrackright}}\ .\]
In our syntax extension, a basic RG sentence can be written as $\rgquint{P}{R}{C}{G}{Q}$, or also as
\[
\isa{rely{\isacharcolon}\ R\ guar{\isacharcolon}\ G\ code{\isacharcolon}\ \isacommand{{\isacharbraceleft}}P\isacommand{{\isacharbraceright}}\ c\ \isacommand{{\isacharbraceleft}}Q\isacommand{{\isacharbraceright}}} ,\]
both of which correspond closer to the notation used in the literature.

For a rely-guarantee quintuple to be meaningful, the rely must preserve both the pre- and postconditions. 
This requirement is formally captured by the notion of \emph{stability} (also called \emph{preservation}), the former being the standard term in the rely-guarantee literature. 
As we shall see, this notion plays a crucial role in the proof rules.

\begin{definition}[Stability]
\label{def:stable}\rm
A set $S$ is \emph{stable} under a relation $R$ 
(written `$stable\ S\ R$') 
if $x \in S \land (x,y) \in R \longrightarrow y \in S$.
\end{definition}

\subsection{Data-Invariant}
\labelsect{data-invariant}

A \emph{data-invariant} is a property that holds at every visible state. 
Consequently, the pre- and postconditions must include the data invariant, and the rely and guarantee must preserve it~\cite{RG-Collette-Jones}.\footnote{There is another class of invariants, called \emph{evolution invariants}, which are not used here.} 
The data-invariant, being part of all four specification components, can be seen as a common clause should be factored out to reduce duplication.

Given a data-invariant $I$ that has been factored out from a quintuple with $\rgquint{P}{R}{C}{G}{Q}$ as the left-over, we can reconstruct the original quintuple by
\[ \rgquint{P \cap I}{F_1~I~R}{C}{F_2~I~G}{Q \cap I}\]
where each of $F_1$ and $F_2$ can be any of the following.
\begin{enumerate}
  \item $lift{\delim}strong~I~R = \{ (x,y) \mid
    x \in I \land y \in I \land (x,y) \in R \}$
  \item $lift{\delim}weak~I~R = \{ (x,y) \mid 
    (x \in I \rightarrow y \in I) \land (x,y) \in R \}$,
\end{enumerate}
where $R$ is any relation on states and $I$ is any set of states. 

As the next lemma shows, $lift{\delim}strong$ is indeed stronger than $lift{\delim}weak$, provided that the relation $R$ contains the identity relation $Id$.
relation $Id$. This assumption typically holds in RG reasoning, when $R$ is a rely or guarantee relation.

\begin{lemma}
\label{lma:invar-options-subset}
$Id \subseteq R \Longrightarrow
 lift{\delim}strong\ I\ R \subseteq 
 lift{\delim}weak\   I\ R$.
\end{lemma}

\begin{proof}
Discharged by the \tw{auto} method in Isabelle/HOL.
Note that this inclusion is not strict.
\end{proof}

More importantly, both $lift{\delim}strong$ and $lift{\delim}weak$ are `correct' in the context of RG reasoning, in the sense that the invariant is stable under each of them, as we show next. (See also \refdef{stable}.)

\begin{lemma}
\label{lma:invar-options-correct}
$stable\ I\ (lift{\delim}strong\ I\ R) \land 
 stable\ I\ (lift{\delim}weak\ I\ R)$.
\end{lemma}

\begin{proof}
Discharged by the \tw{auto} method in Isabelle/HOL.
\end{proof}

Previous works on RG verification have opted for $lift{\delim}weak$, e.g. \cite[\S2.2]{CLH-seL4-verif-24}, \cite[p.18, Eq.(3.c) and (3.d)]{CSim2}, and
\cite[\S4.3]{CSimpl}.
Here we let the rely-handling $F_1$ be $lift{\delim}weak$, but we make the guarantee-handling $F_2$ be $lift{\delim}strong\ G\ I \cup Id$.
This choice simplifies the `guarantee implies rely' subgoal of the parallel composition's inference rule, which is covered later in \refsect{rules}.

In our extended library, an RG sentence with a data-invariant can be written in the following two ways.

\begin{enumerate}[{(}1{)}]

\item \isa{
{\isacharbraceleft}P{\isacharcomma}R{\isacharbraceright}\ 
c\ {\isasymsslash}\ I\ 
{\isacharbraceleft}G{\isacharcomma}Q{\isacharbraceright}}

\item \isa{
rely{\isacharcolon}\ R\ 
guar{\isacharcolon}\ G\ 
inv{\isacharcolon}\ I\ 
code{\isacharcolon}\ 
{\isacharbraceleft}\ P\ {\isacharbraceright}\ 
c\ 
{\isacharbraceleft}\ Q\ {\isacharbraceright}}

\end{enumerate}

\subsection{Annotated Commands}
\labelsect{annotated-commands}

The original RG library defines sequential commands (of type \isa{{\isacharprime}a\ com}, which act on states of type \isa{{\isacharprime}a}) using a simple while-language.
A \emph{parallel command} is a list of sequential commands.

When reasoning about programs, it is common and useful practice
to interleave \emph{assertions} amid instructions,
which illustrates more clearly how the individual instructions affect
the state and how they interact (e.g.~\cite{Complx,OGinIsabelle}).
The commands (\isa{{\isacharprime}a\ com}) in the original library do
not allow for such annotations of assertions, so we define the new type \emph{annotated commands} (\isa{{\isacharprime}a\ anncom}), whose main cases are listed and explained below.

\begin{isabelle} \isanewline
\ \ \isacommand{datatype}\ {\isacharprime}a\ anncom\ {\isacharequal}\ NoAnno\ {\isachardoublequoteopen}{\isacharprime}a\ com{\isachardoublequoteclose}\ {\isacharbar}\ BasicAnno\ {\isachardoublequoteopen}{\isacharprime}a\ {\isasymRightarrow}\ {\isacharprime}a{\isachardoublequoteclose}\isanewline
\ \ \ \ {\isacharbar}\ SeqAnno \quad {\isachardoublequoteopen}{\isacharprime}a\ anncom{\isachardoublequoteclose}\ \ {\isachardoublequoteopen}{\isacharprime}a\ set{\isachardoublequoteclose}\ \ {\isachardoublequoteopen}{\isacharprime}a\ anncom{\isachardoublequoteclose}\isanewline
\ \ \ \ {\isacharbar}\ CondAnno\ {\isachardoublequoteopen}{\isacharprime}a\ bexp{\isachardoublequoteclose}\ {\isachardoublequoteopen}{\isacharprime}a\ anncom{\isachardoublequoteclose}\ {\isachardoublequoteopen}{\isacharprime}a\ anncom{\isachardoublequoteclose}\ \isanewline
\ \ \ \ {\isacharbar}\ WhileAnno\ {\isachardoublequoteopen}{\isacharprime}a\ bexp{\isachardoublequoteclose}\ {\isachardoublequoteopen}{\isacharprime}a\ set{\isachardoublequoteclose}\ {\isachardoublequoteopen}{\isacharprime}a\ anncom{\isachardoublequoteclose}\isanewline
\ \ \ \ {\isacharbar}\ AwaitAnno\ {\isachardoublequoteopen}{\isacharprime}a\ bexp{\isachardoublequoteclose}\ {\isachardoublequoteopen}{\isacharprime}a\ anncom{\isachardoublequoteclose}\isanewline
\ \ \ \ {\isacharbar}\ WeakPre\ \ {\isachardoublequoteopen}{\isacharprime}a\ set{\isachardoublequoteclose}\ \ {\isachardoublequoteopen}{\isacharprime}a\ anncom{\isachardoublequoteclose}
{\isacharbar}\ StrongPost\ {\isachardoublequoteopen}{\isacharprime}a\ anncom{\isachardoublequoteclose}\ \ {\isachardoublequoteopen}{\isacharprime}a\ set{\isachardoublequoteclose}\isanewline
\end{isabelle}

\noindent
To start with, \isa{NoAnno} directly encapsulates a non-annotated command, while \isa{BasicAnno\ f} abbreviates \isa{NoAnno\ {\isacharparenleft}Basic\ f{\isacharparenright}},
where \isa{{\isacharparenleft}Basic\ f{\isacharparenright}} is a non-annotated command that executes the effect of the state-transformation function \isa{f}.
We use state-transformation functions to model \isa{SKIP}, assignments, and atomic blocks. 
Examples of atomic blocks include read-modify-write (RMW) instructions (e.g.\ fetch-and-increment, compare-and-swap), and the coupling of concrete-variable operations with auxiliary-variable operations.

In a sequential composition of two commands (\isa{SeqAnno\ c{\isadigit{1}}\ p\ c{\isadigit{2}}}),
the intermediate assertion \isa{p} serves as the postcondition of \isa{c{\isadigit{1}}} and the precondition of \isa{c{\isadigit{2}}}, thereby decomposing the overall proof obligation into two subgoals.
The if-then-else construct (\isa{CondAnno}) consists of a Boolean expression as guard, and two annotated commands as the then-branch and the else-branch, respectively.
In a while-loop (\isa{WhileAnno}), the Boolean expression is the guard, the set represents an assertion for the state after the guard but before the loop's body, which is the annotated command.
The construct $AwaitAnno\ b\ c$ construct, which mirrors the counterpart in the original library, executes $c$ in one atomic step when the condition $b$ holds. This provides another way to model atomic blocks, in addition to using $BasicAnno$.

An RG sentence may become easier to prove after weakening the precondition or strengthening the postcondition. The constructs \emph{WeakPre} and \emph{StrongPost} allow us to adjust assertions accordingly, with the modified assertions presented in the annotated command.
Finally, similar to the original library, parallel composition for annotated commands is encoded as a list of annotated commands.
The annotated commands in such a list often share a common structure, as in the lock examples presented later in this paper.
Such a \emph{parameterised} parallel composition over the annotated command $c$ is written $\parallel_i c_i$.

\section{Inference Rules and Tactics}\labelsect{infRulesTactics}

We now turn to the RG inference rules for our extended syntax (\refsect{rules}), followed by the tactics built on top of them (\refsect{tactics}), which support both \emph{structured} and \emph{semi-automatic} proof strategies.

\subsection{Inference Rules}\labelsect{rules}

This section summarises the main RG inference rules we apply in this paper, most of which appeal to the notion of \emph{stability} introduced in \refdef{stable}.

The first rule concerns \textsc{Basic} instructions, which encompass single and multiple assignments, \isa{SKIP}, and state transformations in general. 
To guarantee non-interference from the environment, the pre- and postconditions must both be stable under the rely. 
If the initial state satisfies \isa{P}, then \isa{f} must produce a state satisfying \isa{Q}. 
The guarantee must contain the identity relation restricted to \isa{P}, accounting for the possibility that the current thread takes no step.
In addition, the state transformation \isa{f} itself must respect the guarantee.
\begin{equation}\label{rule-basic} 
  \inferrule* [left = Basic]
    { stable\ P\ R \\ 
      stable\ Q\ R \\\\
      \forall s \in P.\ f\ s \in Q \\
      \forall s \in P.\ (s,s) \in G \\
      \forall s \in P.\ (s, f\ s) \in G }
    { \rgquint{P}{R}{Basic\ f}{G}{Q}}
\end{equation}

The rule for spinloops is a specialised version of the original rule for \isa{WHILE}.
As before, the pre- and postconditions must be stable under the rely.
The guarantee must contain the identity-relation restricted to \isa{P}: 
since a spinloop leaves the state unchanged, we can assume that the guarantee contains the full identity relation.
Finally, if a state satisfies the precondition but not the guard,
then we exit the spinloop, and the same state must satisfy the postcondition.
\begin{equation}\label{rule-spinloop} 
  \inferrule* [left = Spinloop]
    { stable\ P\ R \\ 
      stable\ Q\ R \\
      Id \subseteq G \\
      P \cap -b \subseteq Q }
    { \rgquint{P}{R}{ \While{b}{SKIP} }{G}{Q}}
\end{equation}

The two rules above involve non-annotated commands,
as \isa{Basic} commands and spinloops do not need annotations in practice.
The annotated version of all the existing RG rules~\cite{SoundnessRG}
can be implemented in our framework, including the well-known rule for
sequential composition below, where \isa{M} is the `midpoint' assertion.
\begin{equation}\label{rule-seq} 
\inferrule* [left = Seq]
     { \rgquint{P}{R}{C_1}{G}{M} \\ \rgquint{M}{R}{C_2}{G}{Q}}
     { \rgquint{P}{R}{C_1 ; C_2}{G}{Q}}
\end{equation}
\noindent
This rule demonstrates the usefulness of annotated commands.
In contrast to the original, non-annotated version,  we can now explicitly characterise the mid-state as part of the RG sentence.

The most important rules in RG reasoning concern parallel composition. 
Below is the principal \emph{binary} parallel composition rule.
First are the local RG sentences of both components.
Then, the global precondition $P$ must satisfy both local preconditions, and the global rely $R$ must satisfy both local relies.
Next, all possible interference that $C_1$ and $C_2$ may cause (i.e.\ the \emph{union} of the local guarantees) must be contained in the global guarantee $G$, while the global postcondition $Q$ must contain both local postconditions. 
Finally, the possible interference (i.e.\ the guarantee) that one component may cause must be accounted for in the other component's expectation (i.e.\ the rely); this is the intuition behind the last two premises.
\begin{equation}\label{rule-par}
\inferrule* [left = Par2]
    { \rgquint{P_1}{R_1}{C_1}{G_1}{Q_1} \\
      \rgquint{P_2}{R_2}{C_2}{G_2}{Q_2} \\\\
      P_1 \cap P_2 \supseteq P \\
      R_1 \cap R_2 \supseteq R \\
      G_1 \cup G_2 \subseteq G \\
      Q_1 \cap Q_2 \subseteq Q \\\\
      G_2 \subseteq R_1 \\
      G_1 \subseteq R_2 }
    { \rgquint{P}{R}{C_1 \parallel C_2}{G}{Q} }
\end{equation}

The remaining rules, such as the two-branch if-block, one-branch if-block, general loops, and parameterised parallel composition, can be found in our source files~\cite{AFP-entry}.

\subsection{Tactics}\labelsect{tactics}

In interactive proof assistants, a \emph{tactic} (or \emph{method}) is a procedure that transforms proof goals in an attempt to solve them (semi-)automatically:
either the goal is discharged completely, or a number of simpler subgoals remain.

Historically, tactics in Isabelle/HOL were implemented in the ML programming language, 
requiring detailed knowledge of both ML and the internal architecture of Isabelle/HOL.
The \emph{Eisbach} language~\cite{Eisbach} abstracts many of these low-level ML features into high-level constructs within Isabelle/HOL's input language, thereby enabling tactics to be specified in a more natural and accessible way.
Tactics in Eisbach are defined using the same syntax as proofs. 
For example, 
\centerline{
\isa{\isacommand{method}\ conj{\isacharunderscore}solver\ {\isacharequal}\ {\isacharparenleft}rule\ conjI{\isacharsemicolon}\ assumption{\isacharparenright}}
}
\noindent
defines a tactic \isa{conj{\isacharunderscore}solver} that attempts to resolve a conjunction automatically. 
It uses the \emph{structured concatenation} combinator (\isa{{\isacharsemicolon}}), which applies the method \isa{assumption} to all subgoals that emerge from the application of the rule \isa{conjI}.

We have define around ten different tactics in Eisbach.
These fall into two categories:
those for \emph{structured proofs} and those for \emph{automatic proofs}.

\paragraph{Tactics for Structured Proofs}
For each program construct, the corresponding structured-proof tactics applies the corresponding rule in \refsect{rules}, and generates a proof skeleton with named subgoals in the Isar proof language. 
The clearly separated subgoals are particularly useful in the early stages of proof engineering: when the specification is still under development, the effect of each change can be localised and identified with ease.

\newcommand{\rgmethod}{\isa{decompose{\isacharunderscore}and{\isacharunderscore}discharge}}
\paragraph{Tactics with Higher Automation}
The tactics above are mainly aimed at structured proofs.
In the automated style, our tactic, \rgmethod{}
decomposes an \emph{annotated} command, and uses the explicit midpoint predicates
to instantiate free variables in the preconditions of the base inference rules.
In essence, this transfers the statement of midpoint predicates from the proof script
to the statement of the theorem.
The method is designed to expand and eliminate trivial subgoals, but if it is unable to complete
a proof it falls back to a single higher-level subgoal, rather than a leaving the proof engineer
with a proliferation of incomplete and fully expanded subgoals.

This approach results in a `monolithic' theorem, in contrast to treating each line of code as an individual theorem. 
Each approach as its advantages and disadvantages, and these can change throughout the proof.
For instance, before the full structure of a program is known, a line-by-line approach is preferable, as it allows relevant data-type invariants to be developed and the effect of relies to be inspected.
For simpler programs, and for well-understood complex programs, the monolithic approach is a good way of
rapidly checking proofs and for recording the key midpoint predicates in a single place.

As an example we include the such as the `findP' program,
which is a standard example in concurrency verification.
The findP program involves \isa{n} threads that concurrently search
in an array for an entry satisfying some predicate $P$.
Specifically, each thread \isa{i} searches only the array-entries whose
indices are congruent to \isa{i} mod \isa{n}.

This program was verified in the original RG library, with a proof that
consists of more than 25 apply-commands, including many manual choices
of primitive rules and manual rule instantiations.
Using \rgmethod{}, the proof reduces to four unfinished subgoals, most of which require showing that an assignment establishes its postcondition or respects the guarantee. All four were discharged straightforwardly by Sledgehammer~\cite{sledgehammer}.


\section{Abstract Queue Lock}
\labelsec{abstract-queue-lock}

\newcommand{\invIndices}{inv{\delim}indices}

We now study the Abstract Queue Lock, which serves as the abstract specification for queue-based lock implementations.
Later, we shall show that the Ticket Lock (\refsec{ticket-lock}), Circular Buffer Lock (\refsec{circular-buffer-lock}), and MCS Lock (\refsec{mcs-lock}) correctly implements the Abstract Queue Lock.

The state of the Abstract Queue Lock consists of a single variable $queue :: thread{\delim}id\ list$, which is a list of threads (from \refsec{isabelle} that $thread{\delim}id$ is a synonym for the natural numbers). 
The thread at the head of the queue is considered to hold the lock.

This queue represents the threads that are waiting to obtain the lock, and hence each thread can occur in the queue at most once. 
We further assume a finite set of threads with identifiers ranging from $0$ to $N-1$, for some fixed constant $N$.
These assumptions suggest the following invariant.

\begin{definition}[qlock-invar]
\labeldef{queue-invar}\rm
The invariant of the Abstract Queue Lock is the set of states satisfying
\[ distinct\ queue \land set\ queue \subseteq \{ 0 \ldots N-1 \} \ ,\]
where
$distinct :: {\isacharprime}a\ list \Rightarrow bool$ returns $True$ 
if and only if the elements of the given list are all distinct, and
$set :: {\isacharprime}a\ list \Rightarrow {\isacharprime}a\ set$
turns a list into a set.
\end{definition}

The Abstract Queue Lock provides two procedures:
\acquire\ consists of two steps \emph{enqueue} followed by \emph{spin},
while \release\ consists solely of the \emph{dequeue} step.
Below is the pseudocode of these two procedures.
\begin{align*}
  acquire \deq & queue := queue\ @\ [i]; \\
               & \While{i \neq hd\ queue}{\Skip} \\
  release \deq & queue := tl\ queue
\end{align*}

\paragraph{Safety Property}
Since the head of the queue represents the thread that holds the lock, and the head is unique, any lock that implements the Abstract Queue Lock satisfies the \emph{mutual exclusion property}, which is the safety property of locks.
On the other hand, liveness of the Abstract Queue Lock is captured by the rely and guarantee in the next section.

\subsection{Rely and Guarantee of Queues}
\labelsec{queue-contract}

Let $y$ be a thread in the queue $xs$. From the perspective of~$y$, there are two ways the environment can modify the queue: 

\begin{enumerate}
\item
Any thread, which is before $y$ and has reached the head, can dequeue.
For example, $[x_1,x_2,y,z]$ is allowed to become $[x_2,y,z]$ and then $[y,z]$.
\item
New threads can enqueue at the end of the queue.
For example, the queue $[x,y]$ is allowed to become $[x,y,z_1]$ and then $[x,y,z_1,z_2]$.
\end{enumerate}
To formalise these possibilities, we introduce some notation.

\begin{definition}[prefix-before and suffix-after]\rm
Given a list $xs$ of objects and an object $y$,
we define the following. 
\begin{itemize}
  \item
  $\prefixbefore{y}{xs} \deq takeWhile~(\lambda x. x \neq y)~xs$\\
  This denotes the prefix of $xs$ up to (but not including) the first occurrence of $y$.
  \item
  $\suffixafter{y}{xs} \deq tl~(dropWhile~(\lambda x. x \neq y)~xs)$\\ 
  This denotes the suffix of $xs$ from (but not including) the first occurrence of $y$.
\end{itemize}
\end{definition}

With these definitions, we can state the core part of the rely condition of $i$.
Since $xs$ potentially loses elements at its head after environment-steps, 
the new prefix-before must be a suffix of the old prefix-before.
Similarly, as elements may be added at the end of $xs$, 
the new suffix-after must be a prefix of the old suffix-after.
Another part of $i$'s rely is that the environment can neither add $i$ to the queue nor remove $i$ from the queue. 
Hence, at an environment step, $i$ is in the old queue if and only if $i$ is in the new queue.
Combining these observations yields the following definition of the rely condition for thread $i$.

\begin{definition}[qlock-rely]
\labeldef{qlock-rely}\rm
For any thread $i$, the rely of the Abstract Queue Lock (denoted by $qlock{\delim}rely$) consists of pairs $(queue, queue')$ such that:
\begin{align*}
         & \big( i \in queue \longleftrightarrow i \in queue' \big) \\
  \land~ & \big(i \in queue ~@~ queue' \longrightarrow \\
         & \qquad
           suffix~(\prefixbefore{i}{queue}) 
                 ~(\prefixbefore{i}{queue'}) \\
         & \quad \land 
           prefix~(\suffixafter{i}{queue})
                 ~(\suffixafter{i}{queue'}) \big).
\end{align*}
\end{definition}

We now turn to the guarantee condition.
In the context of locks, all components of the concurrent system are identical, and so the guarantee of each thread is simply `to uphold the rely for every other thread'.
To formalise this, we use the following higher-order function.

\begin{definition}[for-others]
\labeldef{for-others}\rm
Let $R$ be an `indexed relation', i.e.\ a function that maps an index (of type $\isatype{a}$) to a relation over type $\isatype{b}$. With $i$ being an index, the notion of `upholding the relations $R~j$ for every $j$ with $j \neq i$' is expressed as:
\begin{align*}
  \forothers{}{} &:: (\isatype{a} \Rightarrow \isatype{b}\ rel) \Rightarrow \isatype{a} \Rightarrow \isatype{b}\ rel \\
  \forothers{R}{i} &\deq \bigcap_{j \neq i} R~j .
\end{align*}
\end{definition}

\begin{definition}[qlock-guar]
\labeldef{qlock-guar}\rm
The guarantee of the Abstract Queue Lock is simply
`$ \forothers{qlock{\delim}rely}{i} $', 
which means that Thread $i$ guarantees to uphold the rely of every other thread.
\end{definition}

\paragraph{Liveness Property}
The rely and guarantee conditions above combine to encapsulate the liveness property of the Abstract Queue Lock. 
First, they express \emph{starvation-freedom}~\cite{book_HSLS}, i.e.\ every thread eventually reaches the head of the queue, provided that the thread at the head of the queue does eventually leave the queue.
Moreover, they ensure that the queue maintains its order: threads reach the head of the queue and obtain the lock in the same order that they join the queue.%
\footnote{
This strengthens a similar property in previous work~\cite{CLH-seL4-verif-24,VSTTE},
which technically allowed threads to `jump' ahead over other threads in the queue.
}
Note that this order need not coincide with the order in which \tw{acquire} is \emph{invoked}, but rather with the order in which threads enqueue.

\subsection{RG Theorems}
\labelsec{qlock-abstract-top-level}

We now formulate the RG theorems that establish the correctness of the Abstract Queue Lock. 
When Thread $i$ attempts to acquire the lock, it first joins the queue by adding itself to the end, at which point $i \in queue$, and then waits until it reaches the head of the queue. 
Thread $i$ now holds the lock, and may enter its critical section.
When it exits its critical section, Thread $i$ removes itself from the head of the queue.

\begin{theorem}[qlock-local]
\labelthm{qlock-local}\rm
The following RG sentence is valid, which represents Thread $i$ locally executing \acquire\ and then \release.
\begin{align*}
  \Rely &= qlock{\delim}rely~i \quad
  \Guar  = \forothers{qlock{\delim}rely}{i} \\
  \Inv  &= qlock{\delim}invar \\
  & \Assert{ i \notin queue } \\
  &queue := queue ~@~ [i] \\
  & \Assert{ i \in queue } \\
  &\While{i \neq hd~queue}{\Skip} \\
  & \Assert{ i = hd~queue } \\
  &queue := tl~queue \\
  & \Assert{ i \notin queue } \\
\end{align*}
\end{theorem}

\begin{proof}
We begin with two applications of the \textsc{Seq} rule, which we instantiate with the internal predicates ($i = hd\ queue$ and $i \in queue$ respectively). 
The overall sentence thus breaks down to three simple sentences: two assignments and one while-loop. 
We then apply the corresponding structured-proof tactics (see \refsec{tactics}) to these three sentences. The resulting simpler proof-obligations are then all easily discharged, either by single Isabelle/HOL commands or by proofs automatically found by the Sledgehammer tool.
\end{proof}

\newcommand{\qlockclient}{\mathsf{qlock}}
\newcommand{\GlobalRely}{Id}
\newcommand{\GlobalGuar}{\_}
\newcommand{\queue}{queue}
\newcommand{\True}{True}

We use this local theorem to prove a top-level statement for an arbitrary number of threads operating in parallel, each repeatedly executing \acquire\ followed by \release. 
This behaviour is captured by the following specification.
\begin{equation}
	\label{eq:qlockclient}
	\qlockclient_i \deq
		\While{True}{(\acquire_i ; \release_i)}  
\end{equation}
A user of the lock (such as a kernel thread) repeatedly acquires and then releases the lock.
We abstract from other tasks (such as the critical section) that the thread may be taking outside of \acquire\ and \release.
We assume that no external behaviour interferes with the lock's variables, which means that the global rely is simply the identity-relation, $\GlobalRely$.

Similarly, we assume that the implementations of \acquire\ and \release\ do not interfere with any other variables of the surrounding system, and hence the top-level guarantee 
expresses that only the lock variables may be modified.
Technically, this condition is simply the universal relation, but can be instantiated to state explicitly that only the relevant variables are modified.
To avoid distraction, we write the global guarantee as an underscore ($\GlobalGuar$) here and throughout.

In addition, the postcondition is $\queue = []$ in the sense that if each thread terminates then the queue will be empty.
Note that the parallel composition never terminates as each thread runs an infinite loop, so strictly speaking the global postcondition is irrelevant.
Nevertheless, we keep the $queue = []$ postcondition explicit as a form of sanity check.
This is also required by the original RG library: \emph{if} a loop terminates the postcondition must be established, regardless of whether or not the loop does terminate.

\begin{theorem}[qlock-global]
\labelthm{qlock-global}\rm
The following RG sentence is valid, which represents a collection of threads, each repeatedly executing \acquire\ and then \release\ -- see \refeqn{eq:qlockclient}.
\begin{align*}
  \Rely &= \GlobalRely \quad
  \Guar  = \GlobalGuar \quad 
  \Inv   = qlock{\delim}invar \\
  &\{ queue = [] \} \ \
  \parallel_i \qlockclient_i  \ \ \
  \{ queue = [] \} 
\end{align*}
\end{theorem}

\begin{proof}
To establish this sentence's validity using a structured proof,
we decompose the top-level parallel composition using the \textsc{ParN} rule's tactics,
and then decompose the infinite loop of $\qlockclient_i$ using the \textsc{While} rule's tactics.
We are now left with the `core' RG sentence of \refthm{qlock-local}, as well as some other side-conditions (which are easily discharged in Isabelle/HOL).

Among the side-conditions is the obligation that the guarantee of each thread $i$ establishes the rely condition of every other thread $j$ in the system.
This is trivial by our use of the $for{\delim}others$ pattern in the relies and guarantees.

We can also prove this sentence monolithically using our automatic tactics \emph{decompose-and-discharge}.
This produces nine subgoals, which can then be discharged automatically with the help of Sledgehammer.
\end{proof}


\section{Ticket Lock}
\labelsect{ticket-lock}

In this section, we model and verify the Ticket Lock as an implementation of the Abstract Queue Lock, following the similar pattern of \refsect{abstract-queue-lock}.
The state of the Ticket Lock consists of three concrete variables and one auxiliary variable:
\begin{align*}
  &\text{(1)}\ myticket :: thread{\delim}id \Rightarrow nat
  &&\text{(2)}\ now{\delim}serving :: nat \\
  &\text{(3)}\ next{\delim}ticket :: nat
  &&\text{(4)}\ aux{\delim}queue :: thread{\delim}id\ list
\end{align*}
Every thread locally stores a ticket number, and this collection of
local variables is modelled globally by the \isa{myticket} function.
When Thread \isa{i} joins the queue, it sets
\isa{myticket\ i} to the current value of \isa{next{\isacharunderscore}ticket},
and atomically increments \isa{next{\isacharunderscore}ticket}.
This corresponds to the atomic Fetch-And-Add instruction,
which is supported on most computer systems.
Thread \isa{i} then waits until the \isa{now{\isacharunderscore}serving} value becomes 
equal to its own ticket number \isa{myticket\ i}.
When Thread \isa{i} leaves the queue, it increments \isa{now{\isacharunderscore}serving}.

This corresponds to the following pseudocode for \acquire\ and \release,
where we use forward function-composition (see \refsec{isabelle}) to model the Fetch-And-Add atomic block and to couple the operation on the auxiliary variable.

\begin{align*}
  acquire \deq
    & (myticket\ i\ := next{\delim}ticket\ \fcomp \\
    & \ next{\delim}ticket := next{\delim}ticket + 1\ \fcomp \\
    & \ aux{\delim}queue := aux{\delim}queue \concat [i]) ; \\
    & \ \While{now{\delim}serving \neq myticket\ i}{\Skip} \\
  release \deq
    & (now{\delim}serving := now{\delim}serving + 1\ \fcomp \\
    & \ aux{\delim}queue := tl\ aux{\delim}queue )
\end{align*}

\noindent
Conceptually, Thread \isa{i} is in the queue if and only if
\isa{now{\isacharunderscore}serving\ {\isasymle}\ myticket\ i},
and Thread \isa{i} is at the head if and only if 
\isa{now{\isacharunderscore}serving\ {\isacharequal}\ myticket\ i}.
These will be formalised and proved after we define the invariant in the next section.

\subsection{Invariant}
\labelsect{ticket-lock-invar}

The invariant of the Ticket Lock consists of a concrete invariant (\refdef{tktlock-invar-concrete}) and a coupling invariant (\refdef{tktlock-invar-coupling}).

\begin{definition}[tktlock-invar-concrete]
\labeldef{tktlock-invar-concrete}\rm
The invariant of the Ticket Lock is the set of states  satisfying
\begin{align*}
  & (now{\delim}serving \leq next{\delim}ticket)\\
    \land~
  &  (1 \leq now{\delim}serving) \\
    \land~
  & (\forall i.\ myticket\ i < next{\delim}ticket) \\
    \land~
  & bij{\delim}betw\ myticket\ tktlock{\delim}contending{\delim}set\ 
    \{ now{\delim}serving\ {\isachardot}{\isachardot}{\isacharless}\  next{\delim}ticket \} \\
    \land~
  & inj{\delim}img\ myticket\ positive{\delim}nats .
\end{align*}
\end{definition}

The first three clauses are simple inequalities.

In the penultimate clause of the invariant, the predicate \isa{bij{\isacharunderscore}betw\ f\ A\ B} holds if and only if
\isa{f} is bijective when its domain is restricted to its domain \isa{A} and its codomain restricted to \isa{B}.
Hence, that clause stipulates that in every valid state \isa{s}, the function \isa{myticket\ s} establishes a bijection between the set of contending threads.
(threads currently in the queue, and whose tickets are not smaller than \isa{now{\isacharunderscore}serving})
and the set of tickets in use 
(those numbers from \isa{now{\isacharunderscore}serving} up to, 
but not including \isa{next{\isacharunderscore}ticket}).

In the final clause, the predicate \isa{inj{\isacharunderscore}img\ f\ B} holds if and only if
\isa{f} is injective when its codomain is restricted to \isa{B}.
Hence, this clause ensures that the function \isa{myticket\ s} is injective when $0$ is excluded
from its codomain.
In other words, all threads with non-zero tickets hold distinct ticket values.

Meanwhile, the coupling invariant relates the concrete variables with the auxiliary variable, by stating that the tickets held by the queuing threads are precisely the contiguous numbers from $now{\delim}serving$ to $next{\delim}ticket - 1$.

\begin{definition}[tktlock-invar-coupling]
\labeldef{tktlock-invar-coupling}\rm 
The coupling invariant of the Ticket Lock is the set of states satisfying
\[ map\ myticket\ aux{\delim}queue =
   [now{\delim}serving \ldots next{\delim}ticket - 1] .\]
\end{definition}

\noindent
The overall invariant of the Ticket Lock ($tktlock{\delim}invar$) is
\[ tktlock{\delim}invar{\delim}concrete
   \cap
   tktlock{\delim}invar{\delim}coupling .\]

\noindent
Recall from the start of \refsect{ticket-lock} that Thread $i$ being in the queue is conceptually equivalent to $now{\delim}serving \leq myticket\ i$. The invariant now allows us to establish these connections formally in Lemma~\ref{lma:tktlock-coupling} below.

\begin{lemma}[coupling-in-queue and coupling-at-head]
\label{lma:tktlock-coupling}\rm
At a state that satisfies the Ticket Lock's invariant, 
the following holds for any thread $i$:
\begin{align*}
  i \in aux{\delim}queue
  &\longleftrightarrow
  now{\delim}serving \leq myticket\ i \\
  at{\delim}head\ i\ aux{\delim}queue
  &\longleftrightarrow
  now{\delim}serving = myticket\ i .
\end{align*}
\end{lemma}

\begin{proof}
See our Isabelle/HOL source files.
\end{proof}

\subsection{Rely and Guarantee}
\labelsect{ticket-lock-contract}

\begin{definition}[tktlock-rely]\rm
For any thread $i$, the rely of the Ticket Lock consists of pairs of states that satisfy the following.
  \begin{align*}
  & myticket\ i = myticket'\ i \\
  \land\ 
  & next{\delim}ticket \leq next{\delim}ticket' \\
  \land\ 
  & now{\delim}serving \leq now{\delim}serving' \\
  \land\ 
  & (now{\delim}serving  \leq myticket\  i \longleftrightarrow
     now{\delim}serving' \leq myticket'\ i) \\
  \land\ 
  & (now{\delim}serving  = myticket\  i \longrightarrow
     now{\delim}serving' = myticket'\ i) \\
  \land\ 
  & queue{\delim}rely\ i\ aux{\delim}queue\ aux{\delim}queue'
\end{align*}
\end{definition}

The rely condition of the Ticket Lock, $tktlock{\delim}rely$ above,
describes the expected behaviour of the environment.
The first clause ensures that the local variable
\isa{myticket\ i} remains unchanged.
The global variables \isa{next{\isacharunderscore}ticket} and \isa{now{\isacharunderscore}serving} must not decrease.
This is captured by the second and third clause of \isa{tktlock{\isacharunderscore}contract}.

The next two clauses state that, across an environment-step, Thread $i$ is in the old queue if and only if $i$ is in the new queue, and that if $i$ holds the lock then $i$ remains holding the lock.
(See Lemma~\ref{lma:tktlock-coupling}.)

The final clause specifies how the environment may modify the auxiliary queue, using $queue{\delim}rely$ from \refdef{qlock-rely} in \refsect{abstract-queue-lock}, where $queue$ and $queue'$ are substituted by $aux{\delim}queue$ and $aux{\delim}queue'$ respectively.

\begin{definition}[tktlock-guar]
\labeldef{tktlock-guar}
The guarantee of thread $i$ is
$\forothers{tktlock{\delim}rely}{i}$.
(See Def.~\ref{def:for-others}.)
\end{definition}

\subsection{RG Theorems}
\labelsect{ticket-lock-theorems}

\begin{theorem}[tktlock-local]
\labelthm{tktlock-local}\rm
The following RG sentence is valid, which represents a thread that executes the Ticket Lock's \acquire\ and then \release.
\begin{align*}
  \Rely &= tktlock{\delim}rely~i \quad
  \Guar  = \forothers{tktlock{\delim}rely}{i} \\
  \Inv  &= tktlock{\delim}invar \\
  & \Assert{ (myticket\ i < now{\delim}serving)
       \land (i \notin aux{\delim}queue) } \\
  &(myticket\ i := next{\delim}ticket\ \fcomp \\
  &\ next{\delim}ticket := next{\delim}ticket + 1\ \fcomp \\
  &\ aux{\delim}queue := aux{\delim}queue \concat [i] ) \\
  & \Assert{ (now{\delim}serving \leq myticket\ i)
       \land (i \in aux{\delim}queue) } \\
  &\While{now{\delim}serving \neq myticket\ i}{\Skip} \\
  & \Assert{ (now{\delim}serving = myticket\ i)
       \land (i = hd\ aux{\delim}queue) } \\
  &(now{\delim}serving := now{\delim}serving + 1\ \fcomp \\
  &\ aux{\delim}queue := tl\ aux{\delim}queue ) \\
  & \Assert{ (myticket\ i < now{\delim}serving)
       \land (i \notin aux{\delim}queue) } \\
\end{align*}
\end{theorem}

\begin{proof}
Similar to the proof of the Abstract Queue Lock counterpart (\refthm{qlock-local}), we apply the \textsc{Seq} rule twice, and decompose into three RG sentences for the three instructions.
We then apply the relevant structured tactics to each, and the subgoals can be discharged easily.
\end{proof}

The overall specification of the Ticket Lock is stated as a parameterised parallel composition, similar to the Abstract Queue Lock (see \refthm{qlock-global} in \refsec{qlock-abstract-top-level}), where each thread runs \acquire\ and then \release\ repeatedly in an infinite loop.
This RG sentence can then be proved, either with a structured proof using \refthm{tktlock-local}, or with a monolithic proof.


\section{Circular Buffer Lock}
\labelsect{array-queue-lock}
\labelsect{circular-buffer-lock}

Under the Ticket Lock, every queuing thread spins on the same $now{\delim}serving$ variable. 
On cache-coherent architectures, this creates extra cache-updating traffic and can degrade the hardware performance.
This problem can be mitigated using queue locks in which each waiting threads spins on a distinct memory location. 
In this section, we specify a Circular Buffer Lock, which is a more involved implementation of the Abstract Queue Lock, inspired by other array-based locks~\cite{anderson-array-lock,graunke-thakkar-array-lock}.

We first introduce the types $thread{\delim}id$ and $index$ to be synonyms of $nat$, and define a new type $flag{\delim}status$, with the two possible values $Pending$ and $Granted$.

The Circular Buffer Lock assumes a fixed number of threads, given by the constant \isa{NumThreads}.
This constant is assumed positive, which we enforce using a \isa{\isacommand{locale}} in Isabelle/HOL.
Based on this, we allocate an array of size \isa{ArraySize}, defined as $NumThreads + 1$.

The state of our Circular Buffer Lock consists of the following fields:

\begin{itemize}

  \item $myindex :: thread{\delim}id \Rightarrow index$
    -- a function that maps each thread to an array-index (where the array is modelled by $flag{\delim}mapping$ below).

  \item $flag{\delim}mapping :: index \Rightarrow flag{\delim}status$
    -- an array of size $ArraySize$ that stores values of type $flag{\delim}status$.

  \item $tail :: index$
    -- an index representing the tail of the queue, which is used when a 
    thread joins the queue.

  \item $aux{\delim}head :: index$
    -- an auxiliary variable that stores the index used by the thread at
    the head of the queue; the head of the queue spins
    on the flag $flag{\delim}mapping\ aux{\delim}head$.

  \item $aux{\delim}queue :: thread{\delim}id\ list$
    -- the auxiliary queue of threads.

  \item $aux{\delim}mid{\delim}release :: thread{\delim}id\ option$
    -- an auxiliary variable that signals if a thread has executed the 
    first instruction of \release, but not the second.

\end{itemize}

We initialise the array of flags with \isa{Granted} at index $0$, and \isa{Pending} in all other entries. 
The indices \isa{tail} and \isa{aux{\isacharunderscore}head} are initialised to \isa{0}.
The queue is initially empty, and no thread is in the middle of \isa{release}.
The definition of the initial state can be found in our source files~\cite{AFP-entry}.

\begin{figure}[tbp]
\centering
\begin{tikzpicture}[
    every node/.style = {rectangle},
    every edge/.style = {draw, ->} ]
  \node (f0) [draw, "0", minimum height = 20] at (0, 2) {Granted};
  \node (f1) [draw, "1", minimum height = 20] at (1.49, 2) {Pending};
  \node (f2) [draw, "2", minimum height = 20] at (2.97, 2) {Pending};
  \node (t0) at (0, 0) {Thread 0};
  \node (t1) at (2, 0) {Thread 1};
  \path (t0) edge node [left]
            {$myindex$ 0} (f1);
  \path (t1) edge node [right]
            {$myindex$ 1} (f0);
\end{tikzpicture}
\caption{Example state of the circular-buffer lock}
\labelfig{circular-buffer-example}
\end{figure}
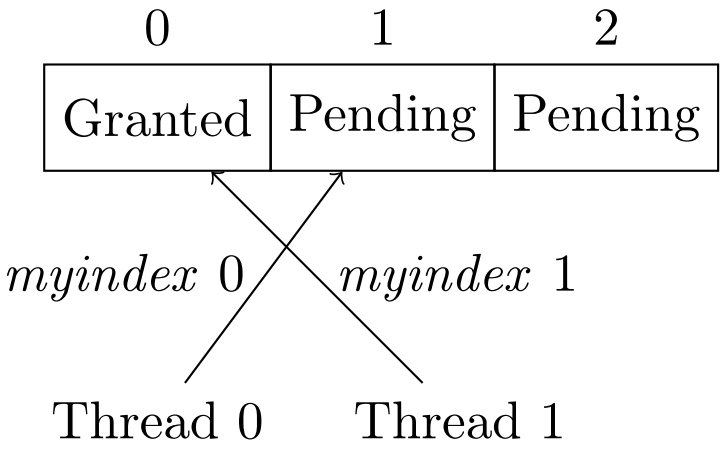

A typical state is illustrated in \reffig{circular-buffer-example}. 
There are two Threads $0$ and $1$, with the auxiliary queue being $[1,0]$. 
Thread $1$ holds index \isa{myindex\ {\isadigit{1}} = 0}.
As the zeroth entry of the array of flags is \isa{Granted}, Thread $1$ holds the lock. 
Thread $0$ holds index \isa{myindex\ {\isadigit{0}} = 1}, and therefore spins on the flag with index $1$, waiting for it to become \isa{Granted}.

Similar to the previous queue locks, the \acquire\ procedure of the Circular Buffer Lock consists of two conceptual steps.
(1) Thread $i$ joins the queue by writing the value of the global index $tail$ into its local variable $myindex\ i$,
and atomically increments $tail$ modulo the array size.
(2) Thread $i$ then spins on its flag, which is the entry in the array at index $myindex\ i$.
When this flag changes from \isa{Pending} to \isa{Granted}, the thread has reached the head of the queue.

\renewcommand{\mod}{\mathrel{\mathrm{mod}}}

These steps correspond to the following pseudocode on the concrete variables.
\begin{align*}
  acquire \deq
    & ( myindex[i] := tail\ \fcomp \\
    & \ tail := (tail + 1) \mod ArraySize ) \\
    & \While{flag{\delim}mapping\ (myindex\ i) = Pending}{\Skip}
\end{align*}

As for \release,
Thread \isa{i} sets its flag to \isa{Pending},
and then sets the flag of the next thread to \isa{Granted}.
The latter corresponds to `next' entry in the array,
modulo the array size.
This corresponds to the following pseudocode.
\begin{align*}
  release \deq
    & flag{\delim}mapping [myindex\ i] := Pending ; \\
    & flag{\delim}mapping [(myindex\ i + 1) \mod ArraySize] := Granted
\end{align*}

\paragraph{Auxiliary Variables}
The \release\ procedure consists conceptually of the single step of exiting the queue, but is implemented as two separate instructions.
Hence, the auxiliary variable $aux{\delim}mid{\delim}release$ indicates when a thread is between the two instructions, allowing us to express assertions at this particular point.

The other auxiliary variables, $aux{\delim}head$ (the head-index) and $aux{\delim}queue$, store information that can in principle be inferred from the concrete
variables.
However, making this information explicit significantly simplifies the verification.

In the program, these auxiliary variables need to be updated atomically together with the relevant instructions. 
The code for \release\ with auxiliary variables is given below.
The auxiliary variables are added to \acquire in a similar way.

\begin{align*}
  release \deq
    & ( flag{\delim}mapping [myindex\ i] := Pending\ \fcomp \\
    & \ aux{\delim}mid{\delim}release := Some\ i ) ; \\
    & ( flag{\delim}mapping [(myindex\ i + 1) \mod ArraySize]
        := Granted\ \fcomp \\
    & \ aux{\delim}queue := tl\ aux{\delim}queue\ \fcomp \\
    & \ aux{\delim}head := (aux{\delim}head + 1) \mod ArraySize\ \fcomp \\
    & \ aux{\delim}mid{\delim}release := None )
\end{align*}

\subsection{Invariant\labelsect{array-queue-lock-invar}}

The invariant of the Circular Buffer Lock is stated in several parts. 
In the following, we discuss the more involved clauses.

\begin{definition}[cblock-invar-flag]\labeldef{cblock-invar-flag}
The set $cblock{\delim}invar{\delim}flag$ consists of states that satisfy:
\begin{align*}
  & (\forall i \neq aux{\delim}head.\ flag{\delim}mapping = Pending) \\
  \land\ 
  & (flag{\delim}mapping\ aux{\delim}head = Pending \longleftrightarrow
     aux{\delim}mid{\delim}release \neq None)
\end{align*}
\end{definition}

In \refdef{cblock-invar-flag}, the two clauses state:
(1)
At every index that is not the head index, the flag
must be \isa{Pending}.
(2) As for the head-index itself, there are two possibilities.

When the thread at the head of the queue invoked \isa{release} 
but has only executed its first instruction, 
\isa{aux{\isacharunderscore}mid{\isacharunderscore}release}
becomes set to \isa{Some\ i};
in this case, the flag at the head-index is set to \isa{Pending}, 
but the thread remains in the queue. 
In all other cases, \isa{aux{\isacharunderscore}mid{\isacharunderscore}release\ {\isacharequal}\ None}, 
and the flag at the head-index is always \isa{Granted}.

\begin{definition}[cblock-invar-queue]\labeldef{cblock-invar-queue}
The set $cblock{\delim}invar{\delim}queue$ consists of states that satisfy:
\begin{align*}
  & (\forall i \in aux{\delim}queue \longrightarrow i < NumThreads) \\
  \land\ 
  & (map\ myindex\ aux{\delim}queue = used{\delim}indices)
\end{align*}
\end{definition}

Here, $used{\delim}indices$ is the list of indices used by the queuing threads; its exact definition can be found in our source files~\cite{AFP-entry}.
The clause involving \isa{map} further implies a number of properties, 
such as the distinctness of \isa{aux{\isacharunderscore}queue}
(which mirrors the invariant of the Abstract Queue Lock),
and the injectivity of \isa{myindex}
(i.e.\ each queuing thread has a unique index).

The overall invariant, \emph{cblock-invar}, is the
conjunction of the invariant-clauses above,
with three additional simple inequalities concerning \isa{tail}, \isa{aux{\isacharunderscore}head}, and \isa{NumThreads},
which are omitted here and can be found in our source files~\cite{AFP-entry}.

\subsection{Rely and Guarantee}\labelsect{array-queue-contract}

The rely (and subsequently the guarantee) of the Circular Buffer Lock is devised along the observations:
(1) 
local variables do not change;
(2) 
global variables may change; and
(3) 
auxiliary variables change similarly as in the Abstract Queue Lock.
The first two points are covered by $cblock{\delim}rely{\delim}raw$, set out in \refdef{cblock-rely-raw} below.

\begin{definition}[cblock-rely-raw]\labeldef{cblock-rely-raw}
For any thread $i$, the relation $cblock{\delim}rely{\delim}raw$ consists of pairs of states that satisfy the following.
\begin{align*}
  & myindex\ i = myindex'\ i \\
  \land\ 
  & (i \in aux{\delim}queue
     \longrightarrow flag{\delim}mapping\ (myindex\ i) = Granted \\
  & \ \ \longrightarrow flag{\delim}mapping'\ (myindex'\ i) = Granted)
\end{align*}
\end{definition}

The intuition of this definition is as follows.
The only local variable \isa{myindex\ i} does not change.
The global variable \isa{tail} may change, but is not included in the contract, as changes to \isa{tail} are not restricted.
However, the other global variable \isa{flag{\isacharunderscore}mapping} is allowed to
change only in specific ways. As \isa{flag{\isacharunderscore}mapping} stores
information about the head of the conceptual queue, its allowed
changes naturally relate to the \emph{head stays the head} property. 
Under the Circular Buffer Lock, Thread \isa{i} is at the head of the queue when \isa{flag{\isacharunderscore}mapping\ {\isacharparenleft}myindex\ i{\isacharparenright}\ {\isacharequal}\ Granted}.
Meanwhile, note that \isa{myindex\ i} can become outdated if Thread \isa{i} is not in the queue. Hence, we need the premise \isa{i\ {\isasymin}\ set\ aux{\isacharunderscore}queue} before the \emph{head stays the head} statement in the final clause of \refdef{cblock-rely-raw}.

\begin{definition}[cblock-rely-aux]\labeldef{cblock-rely-aux}
For any thread $i$, the relation $cblock{\delim}rely{\delim}aux$ consists of pairs of states that satisfy the following.
\begin{align*}
  & queue{\delim}rely\ i\ aux{\delim}queue\ aux{\delim}queue' \\
  \land\ 
  & (at{\delim}head\ i\ aux{\delim}queue \longrightarrow \\
  & \ at{\delim}head\ i\ aux{\delim}queue' \land
      aux{\delim}mid{\delim}release = aux{\delim}mid{\delim}release')
\end{align*}
\end{definition}

Moving to the auxiliary variables,
first we require any change to $aux{\delim}queue$ to satisfy the rely of the queue (see \refdef{qlock-rely}).
As for \isa{aux{\isacharunderscore}mid{\isacharunderscore}release}, only the head of the queue can invoke \release\ and hence modify $aux{\delim}mid{\delim}release$;
this is described by the second clause.

Finally, the overall rely, \emph{cblock-rely}, is the intersection of \emph{cblock-rely-raw} and \emph{cblock-rely-aux}.

\subsection{RG Theorems}
\labelsect{array-queue-theorems}

\begin{theorem}[cblock-local]
\labelthm{cblock-local}
The following RG sentence is valid, which represents a thread that executes the Circular Buffer Lock's \acquire\ and then \release.
\begin{align*}
  \Rely &= cblock{\delim}rely~i \quad
  \Guar  = \forothers{cblock{\delim}rely}{i} \\
  \Inv  &= cblock{\delim}invar \\
  & \Assert{ i \notin aux{\delim}queue } \\
  &( myindex[i] := tail\ \fcomp \\
  &\ tail := (tail + 1) \mod ArraySize\ \fcomp \\
  &\ aux{\delim}queue := aux{\delim}queue \concat [i] ) \\
  & \Assert{ i \in aux{\delim}queue } \\
  &\While{flag{\delim}mapping\ (myindex\ i) = Pending}{\Skip} \\
  & \Assert{ (at{\delim}head\ i\ aux{\delim}queue)
       \land (aux{\delim}mid{\delim}release = None) } \\
  &( flag{\delim}mapping [myindex\ i] := Pending\ \fcomp \\
  &\ aux{\delim}mid{\delim}release := Some\ i ) \\
  & \Assert{ (at{\delim}head\ i\ aux{\delim}queue)
       \land (aux{\delim}mid{\delim}release = Some\ i) } \\
  &( flag{\delim}mapping [(myindex\ i + 1) \mod ArraySize]
        := Granted\ \fcomp \\
  &\ aux{\delim}queue := tl\ aux{\delim}queue\ \fcomp \\
  &\ aux{\delim}head := (aux{\delim}head + 1) \mod ArraySize\ \fcomp \\
  & \ aux{\delim}mid{\delim}release := None ) \\
  & \Assert{ i \notin aux{\delim}queue }
\end{align*}
\end{theorem}

This theorem and the omitted global parallel composition theorem are motivated similarly to the previous locks, and can be proved by similar methods (despite with different complexities).
We refer to our source files~\cite{AFP-entry}.


\section{MCS Lock}
\labelsec{mcs-lock}
\labelsec{background-mcs}

Whereas the Circular Buffer Lock implements the queue as an array-list with a pre-allocated size, the queue can also be implemented as a linked list, as in the CLH Lock and the MCS Lock (see~\cite{scott-13}).
Compared with array-list queue locks, the main advantages of pointer-based linked-list queue locks include: allowing unbounded number of threads, and smaller space requirement.

We have modelled and verified the CLH Lock~\cite{CLH-seL4-verif-24} before, using an earlier, cruder version of the framework we present here. 
We have since updated that model and proof in our second AFP entry~\cite{AFP-entry-2}.
In the rest of this article, we present two models of the MCS Lock; the corresponding definitions, theorems, and proofs can be found in our second AFP entry~\cite{AFP-entry-2}.

\reffiglong{mcs-code} depicts the code of the MCS Lock.
It makes use of two \emph{atomic primitives}: the \tw{swap} on Line 4 of \acquire\ and the \tw{cas} on Line 4 of \release.

\begin{figure*}[t]

\begin{tabular}{l|l}

\begin{lstlisting}
void acquire(lock mylock, qnode* myptr) {
  myptr -> next = NULL;
  myptr -> waiting = true;
  qnode *prev = swap(mylock.tail, myptr);
  if prev != NULL {
    prev -> next = myptr;
    while myptr -> waiting {}
  }
}
\end{lstlisting}

& \qquad

\begin{lstlisting}
void release(lock mylock, qnode* myptr) {
  qnode *succ = myptr -> next;
  if succ == NULL {
    if cas(mylock.tail, myptr, NULL) {
      return;
    }
    succ = myptr -> next;
    while succ == NULL {
      succ = myptr -> next;
    }
  }
  succ -> waiting = false;
}
\end{lstlisting}

\end{tabular}

\caption{Code of the MCS Lock
(Definitions of structs `qnode' and `lock' omitted.)}
\labelfig{mcs-code}
\end{figure*}

\begin{definition}\rm
The \emph{\tw{swap(p,v)}} instruction takes two arguments
of types \tw{*a} and \tw{a}, respectively, and returns a value of type \tw{a} and a side-effect.
It carries out the following instructions in one atomic step:
\emph{\tw{t = *p; *p = v; return t}}.
\end{definition}

\begin{definition}
\labeldef{cas}\rm
The \emph{compare-and-swap} instruction \emph{\tw{cas(p,v0,v1)}}
takes three arguments of types \tw{*a}, \tw{a}, and \tw{a}, respectively. 
It returns a Boolean value and a side-effect,
by carrying out the following instructions in one atomic step:

\begin{center}
\emph{\tw{t = (*p == v0); if (t) *p = v1 ; return t}}
\end{center}
\end{definition}

Returning to the workings of the MCS Lock:
the nodes in the linked list are of the type \tw{qnode}, consisting of a pointer to the next qnode in the queue \tw{next} , together with a Boolean flag \tw{waiting}.
The lock is identified by the type \tw{lock}, which consists of the single pointer to the \tw{tail} qnode.

Both \acquire\ and \release\ use a unique lock-identifier and a qnode as arguments. The latter is supplied by the thread that invokes the procedures.

The procedure  \acquire\  begins by initialising the fields of the thread's own qnode (Lines 2 and 3). 
It then uses the  instruction \tw{swap} to set the local qnode-pointer \tw{prev} to point to the original \tw{tail}, and to set the new \tw{tail} to be the thread's own qnode (Line 4). 
If \tw{prev} is null, this means that the queue was originally empty, so the thread obtains the lock straightaway.
Otherwise, it sets its predecessor's \tw{next} field to point to itself (Line 6), and spins on the \tw{waiting} field of its own qnode (Line 7). 

The procedure \release\ first stores the thread's \tw{next} field into the local variable \tw{succ} (Line 2). 
If \tw{succ} is not null, then the thread knows that it has a successor, and moreover knows the identity of the successor. 
In this case, execution proceeds directly to Line 12, where the successor's \tw{waiting} flag is set to false.

If, however, \tw{succ} is null, it could be either that the thread is the last in queue, or that the thread has a successor but that successor has not executed Line 6 of \acquire. 
The \tw{cas} instruction on Line 4 tests for the first of these scenarios; 
if the thread really was the last in the queue, then the \tw{cas} instruction sets the shared \tw{tail} to null, representing an empty queue, and directly \tw{return}s.

If the \tw{cas} comparison fails, then \tw{tail} remains unchanged, and Lines 7--10 repeatedly load the \tw{next} pointer until a non-null value is loaded. Once the \tw{next} pointer is loaded with the identity of the successor's qnode, the thread updates that qnode's \tw{waiting} flag (Line 12) and finishes the procedure.
For further explanations and examples illustrating the behaviour of the MCS Lock, we refer the reader to books by Scott~\cite[\S 4.3.1]{scott-13} and Herlihy et al.~\cite[\S 7.5.3]{book_HSLS}.


\subsection{Intermediate MCS}
\labelsec{mcs-0}

We first develop a formulation of the MCS Lock at an intermediate level of abstraction, which we refer to as MCS-0.
The verification of this intermediate version yields specifications that subsequently serve as the basis for the RG specification of the concrete MCS lock.

Referring back to the \acquire\ of the original MCS (\reffig{mcs-code}),
Line~4 essentially retrieves  the identity of the last element of the queue, while simultaneously enqueuing the current thread.
Line~5 checks if the queue is empty.
If  so, the thread acquires the lock straightaway.
Otherwise, the thread informs its predecessor of its identity, and spins until the process becomes the head of the queue.
Note that the assignment of Line~6 can be abstracted to simply setting a Boolean value $knows{\delim}succ$.
Based on these observations, we define the state of MCS-0. 

\begin{definition}[mcs0-state]\rm
The type mcs0-state is a record that consists of the following fields.
\begin{align*}
  knows{\delim}succ
    &:: thread{\delim}id \Rightarrow bool 
& queue
    &:: thread{\delim}id ~ list \\
  waiting
    &:: thread{\delim}id \Rightarrow bool 
& casResult
    &:: thread{\delim}id \Rightarrow bool \\
  prev 
    &:: thread{\delim}id \Rightarrow thread{\delim}id ~ option 
\end{align*}
\end{definition}




\begin{figure*}[t]

\begin{tabular}{l|l} 

\begin{tabular}{ll}
  & $acquire() =$ \\
  & $\Assert{ i \notin queue }$ \\
1 & $\knowssucc\ i = False$ \\
  & $\Assert{ i \notin queue \land \lnot \knowssucc\ i }$ \\
2 & $wait\ i = True$ \\
  & $\Assert{ i \notin queue \land \lnot \knowssucc\ i \land wait\ i }$ \\
3 & $\langle prev\ i = opt{\delim}last\ queue;$ \\
  & \quad   $queue = queue ~@~ [i] \rangle$ \\
  & $\AssertL{ i \in queue \land wait\ i \land}$ \\
  & $\AssertR{ \predsati{queue}{\lnot \knowssucc\ h} }$ \\
4 & $\IfThen{prev\ i \neq None}{}$ \\
5 & \qquad $\knowssucc\ (the\ (prev\ i)) = True$ \\
  & \qquad $\AssertL{ i \in queue \land prev\ i \neq None }$ \\
  & \qquad \quad $\AssertR{ \predsati{queue}{\lnot \knowssucc\ h} }$ \\
6 & \qquad $\While{wait\ i}{\Skip}$ \\
  & \qquad $\Assert{ at{\delim}head\ i\ queue }$ \\
7 & \twb{fi} \\
  & $\Assert{ at{\delim}head\ i\ queue }$ \\  
\end{tabular}

& 

\begin{tabular}{ll}
  & $release() =$ \\
  & $\Assert{ at{\delim}head\ i\ queue }$ \\
1 & $\casResult\ i = False$ \\
  & $\Assert{ at{\delim}head\ i\ queue \land \lnot \casResult\ i }$ \\
2 & $\langle \IfThen{queue = [i]}{}$ \\
  & \quad $\casResult\ i = True; queue = []$ \\
  & $\AssertL{ (\casResult\ i \land i \notin queue) }$ \\
  & \quad $\AssertM{ \lor (\lnot \casResult\ i \land at{\delim}head\ i\ queue }$ \\
  & \qquad $\AssertR{ \land (\exists j.\ prefix\ [i,j]\ queue)) }$ \\
3 & $\IfThen{\lnot \casResult\ i}{}$ \\
4 & \qquad $\While{\lnot \knowssucc\ i}{\Skip}$ \\
  & \qquad $\AssertL{ \lnot \casResult\ i \land at{\delim}head\ i\ queue }$ \\
  & \qquad $\AssertR{ \quad \land (\exists j.\ prefix\ [i,j]\ queue) \land \knowssucc\ i }$ \\
5 & \qquad $\langle queue = tl\ queue ; wait\ (hd\ queue) = False \rangle$ \\
  & \qquad $\Assert{ i \notin queue }$ \\
6 & \twb{fi} \\
  & $\Assert{ i \notin queue }$
\end{tabular}

\end{tabular} 

\caption{Annotated code of MCS-0}
\labelfig{mcs-0-code}
\end{figure*}

\reffig{mcs-0-code} presents the annotated code of \acquire\ and \release.
In \release, we model a \tw{cas} instruction as an if-statement enclosed in an atomic block. 
This carries out the potential side effect, while storing the Boolean return-value in the local variable $\casResult$. 
Later, the rely relation which ensure that $\casResult$ is free from interference. 
In the original code (\reffig{mcs-code}), \release\ terminates immediately if the \tw{cas} instruction returns true (Lines 4 and 5).
In MCS-0 (\reffig{mcs-0-code}),
this behaviour is equivalent to executing the rest of the procedure if $\casResult$ is false (Line 3 in \reffig{mcs-0-code}). 
The remaining Lines~7--9 of the original \release\ (\reffig{mcs-code}) are abstracted to Lines 4 and 5 in \reffig{mcs-0-code}, 
while Line 12 in \reffig{mcs-code} is completed abstracted away.
Finally, we define the following abbreviation for describing properties of the predecessor-thread in the queue. 
This will simplify the specification later.

\begin{definition}[predecessor-satisfies] \rm
The higher-order function $\predsat$ takes 
(1) a list $xs$ over values of type $a$, 
(2) a value $y$ of type $a$, and
(3) a predicate $f$ over the type $a$.
It returns true if and only if every predecessor of $y$ in $xs$ satisfies the predicate $f$.\\[-3ex]
\begin{align*}
  \predsat &:: a\ list \Rightarrow a \Rightarrow (a \Rightarrow bool) \Rightarrow bool \\
  \predsat\ xs\ y\ f &\deq \forall x.\ sublist\ [x,y]\ xs \longrightarrow f\ x
\end{align*}
\end{definition}

When using $\predsat$ we use a $\lambda$-expression to characterise the predecessor. 
For example, $\predsat\ xs\ y\ (\lambda x.\ x < y)$ effectively abbreviates $\forall x.\ sublist\ [x,y]\ xs \longrightarrow x < y$.
Note that $\predsat$ holds vacuously if $y$ does not occur in the list or does not have a predecessor.
%

\subsubsection{Invariant}

The overall invariant of MCS-0 consists of three parts.
Below, we provide their intuitions, while stating their formal definitions in Table~\ref{table:compare-mcs}.


\begin{table}[p]
  \caption{Specifications of MCS-0 and MCS-2}
  \label{table:compare-mcs}

  \footnotesize{

  \begin{tabular}{|l|l|}\hline
    MCS-0 (intermediate) & MCS-2 (concrete) \\\hline\hline
    $distinct\ queue$ & $distinct\ \auxqueue$ \\\hline
    inv-prev $\equiv \forall i.\ prev\ i \neq Some\ i\ \land
      \big( i \in     queue \longrightarrow$ &
    inv-prev $\equiv \forall i.\ i \in \auxqueue \longrightarrow$ \\
    $\quad (prev\ i = None \rightarrow \athead{i}{queue})$ &
    $\quad (prev\ i = Null \rightarrow \athead{i}{\auxqueue})$ \\
    $\land (prev\ i \neq None \rightarrow
      wait\ i = \lnot \athead{i}{queue})$ &
    $\land (prev\ i \neq Null \rightarrow
      wait\ (mynode\ i) = \lnot \athead{i}{\auxqueue})$ \\
    $\land (\predsati{queue}{prev\ i = Some\ h}) \big)$ &
    $\land (\predsati{\auxqueue}{prev\ i = myptr\ h})$ \\\hline
    inv-last $\equiv$ & inv-last $\equiv$ \\
    $queue \neq [] \rightarrow \lnot knows{\delim}succ\ (last\ queue)$ &
    $\auxqueue \neq [] \rightarrow
      \nextnode\ (mynode\ (last\ \auxqueue)) = Null$ \\\hline
    & inv-tail $\equiv$ \\
    & $tail = \text{if}\ \auxqueue \neq [] \quad
              \text{then}\ myptr\ (last\ \auxqueue) \quad
              \text{else}\ Null$ \\\hline
    & inv next $\equiv \forall i.\ i \in \auxqueue \longrightarrow$ \\
    & $\nextnode\ (mynode\ i) = Null \lor$ \\
    & $(\exists j.\ \nextnode\ (mynode\ i) = myptr\ j \land
                    sublist\ [i,j]\ \auxqueue)$ \\\hline
    & inv ptr $\equiv inj\ myptr \land (\forall i.\ myptr\ i \neq Null)$
    \\\hline\hline
    contract-local-id: $prev, \casResult$ &
    contract-local-id: $prev, succ, \casResult, myptr$ \\\hline
    contract-queue & contract-queue \\\hline
    contract-wait $\equiv$ &
    contract-wait $\equiv$ \\
    $wait'\ i \neq wait\ i \longrightarrow (i \in queue$ &
    $wait\ (mynode\ i) \neq wait\ (mynode'\ i)
      \longrightarrow (i \in \auxqueue$\\
    \quad $\land hd\ queue \neq i \land hd\ queue' = i$ &
    \quad $\land hd\ \auxqueue \neq i \land hd\ \auxqueue' = i$ \\
    \quad $\land wait\ i \land \lnot wait'\ i)$ &
    \quad $\land wait\ (mynode\ i) \land \lnot wait\ (mynode'\ i))$ \\\hline
    rely-knows-succ $\equiv \knowssucc'\ i \neq \knowssucc\ i \rightarrow$ &
    rely-knows-succ $\equiv \nextnode\ (mynode\ i) \neq \nextnode\ (mynode'\ i) \rightarrow$ \\
    $i \in queue' \land i \neq last\ queue' \land \lnot \knowssucc\ i$ &
    $i \in \auxqueue' \land i \neq last\ \auxqueue' \land \nextnode\ (mynode\ i) = Null$ \\\hline
    rely-head $\equiv \predsat\ queue\ i\ (\lambda\ h.$ &
    rely-head $\equiv \predsat\ \auxqueue\ i\ (\lambda\ h.$ \\
    \quad $\lnot \knowssucc\ h
      \rightarrow sublist\ [h,i]\ queue')$ &
    \quad $\nextnode\ (mynode\ h) = Null
      \rightarrow sublist\ [h,i]\ \auxqueue')$ \\\hline
    rely-prev $\equiv \predsat\ queue\ i\ (\lambda\ h.$ &
    rely-prev $\equiv \predsat\ \auxqueue\ i\ \big( \lambda\ h.$ \\
    \qquad $\knowssucc\ h = \knowssucc'\ h)$ &
    \quad $\nextnode\ (mynode\ h) = \nextnode'\ (mynode\ h) \big)$ \\\hline
    guar-knows-succ $\equiv$ &
    guar-knows-succ $\equiv$ \\
    $(\knowssucc\ i \neq \knowssucc'\ i$ &
    $(\nextnode\ (mynode\ i) \neq \nextnode\ (mynode'\ i)$ \\
    \quad $\rightarrow i \notin queue \land \lnot \knowssucc'\ i) \land$ &
    \quad $\rightarrow i \notin \auxqueue \land
                       \nextnode\ (mynode'\ i) = Null) \land$ \\
    $(\forall h.\ h \neq i \land \knowssucc\ h \neq \knowssucc'\ h$ &
    $(\forall h.\ h \neq i \land
                  \nextnode\ (mynode\ h) \neq \nextnode\ (mynode'\ h)$ \\
    \quad $\rightarrow \lnot \knowssucc\ h \land \knowssucc'\ h$ &
    \quad $\rightarrow \nextnode\ (mynode\ h) = Null
                 \land \nextnode\ (mynode'\ h) \neq Null$ \\
    \quad $\land prev\ i = Some\ h
           \land sublist\ [h,i]\ queue)$ &
    \quad $\land prev\ i = myptr\ h
           \land sublist\ [h,i]\ \auxqueue)$ \\\hline
    guar-head $\equiv \forall j.\ 
      sublist\ [i,j]\ queue \rightarrow$ &
    guar-head $\equiv \forall j.\ 
      sublist\ [i,j]\ \auxqueue \land$ \\
    \quad $ \lnot \knowssucc\ i \rightarrow sublist\ [i,j]\ queue'$ &
    \quad $\nextnode\ (mynode\ i) = Null
      \rightarrow sublist\ [i,j]\ \auxqueue'$ \\\hline
  \end{tabular}

  } 

\end{table}

\begin{definition}[mcs0-inv-prev]\rm
This invariant-clause concerns the variable $prev$.
First we require $prev\ i \neq Some\ i$, as the predecessor of $i$ should never be $i$ itself.
Then, for every $i$ in the queue:
\begin{itemize}
\item
If $prev\ i$ is None, then it must be the case that $i$ joined the empty queue and is at the head of the queue.
\item
If $prev\ i$ is not None, then whether $i$ is at the head depends on the value of the $wait$ flag:
the thread $i$ is at the head if and only if $wait\ i$ is false.
\item
Finally, if $i$ is preceded by another thread $h$ in the queue, then $prev\ i$ must store the identity of this $h$.
\end{itemize}
\end{definition}
\noindent 
Note that the value stored as $prev\ i$ can become outdated.
Suppose the queue initially consists of $h$ followed by $i$.
When the predecessor $h$ leaves the queue and thereby makes $i$ the head, the value $prev\ i$ remains $Some\ h$ despite $i$ no longer having a predecessor.
Hence, $i$ being at the head does not imply that $prev\ i$ is None, and $prev\ i = Some\ h$ does not imply that $h$ is the predecessor of $i$.

\begin{definition}[mcs0-inv-last] \rm
Given a non-empty queue, its last thread's $\knowssucc$ value must be false, as the last thread has no successor.
\end{definition}

\begin{definition}[mcs0-inv-queue] \rm
Same as in the Abstract Queue Lock (see \refdef{queue-invar}), every thread in the queue should be distinct, and with ID between 0 and $N - 1$.
\end{definition}

\subsubsection{Rely and Guarantee}

We begin with three clauses that appear in both the rely and the guarantee relations.
In what follows, let $i$ range over values of type $thread{\delim}id$, and let $(s, s')$ be a pair of states of type $mcs0{\delim}state$.

\begin{definition}[mcs0-contract-locals-id]\rm
The variables $prev$ and $\casResult$ are local, and should not be modified by the environment.\\
\centerline{$prev\ i = prev'\ i\ \land \casResult\ i = \casResult'\ i$.}
\end{definition}

\begin{definition}[mcs0-contract-queue]\rm
The $queue$ satisfies the rely of the abstract queue, as developed in \refdef{qlock-rely}: $(queue, queue') \in qlock{\delim}rely$.
\end{definition}

\begin{definition}[mcs0-contract-wait]
\labeldef{mcs0-contract-wait}\rm
If $wait\ i$ is modified by the environment, it must be the case that $i$ is in the queue and becomes the head, and that $wait\ i$ is changed from true to false.
\vspace*{-1mm}
\begin{align*}
  wait'\ i \neq wait\ i\longrightarrow\ &  (i \in queue \\
                 &\ \land\ hd\ queue \neq i \land hd\ queue' = i \\
                 &\ \land\ wait\ i \land \lnot wait'\ i)
\end{align*}
\end{definition}

Next, we consider the clauses that appear in either the rely- or the guarantee relation.

\begin{definition}[mcs0-rely-knows-succ]
\labeldef{mcs0-rely-knows-succ}\rm
If $\knowssucci$ is modified by the environment, it must be the case that $i$ is in the queue and is not the last of the new queue, and that $\knowssucci$ is changed from false to true.
\begin{align*}
  \knowssucc'\ i \neq \knowssucc\ i \longrightarrow\ 
  & (i \in queue\\
  & \ \land\ last\ queue' \neq i\\
  & \ \land\ \lnot \knowssucc\ i \land \knowssucc'\ i)
\end{align*}
\end{definition}

\begin{definition}[mcs0-rely-head]\rm
If the predecessor $h$ of $i$ does not know its successor, then $h$ will not leave the queue, i.e.\ $[h,i]$ remains a sublist of the new queue. 
\[ \predsati{queue}{\lnot \knowssucc\ h \longrightarrow sublist\ [h,i]\ queue'} \]
\end{definition}

\begin{definition}[mcs0-rely-prev]\rm
The $\knowssucc$ value of the predecessor $h$ should not be modified by the environment, as this value should only be updated by the current thread.
\[ \predsati{queue}{\knowssucc\ h = \knowssucc'\ h} \]
\end{definition}

We now turn to the guarantee clauses.

\begin{definition}[mcs0-guar-knows-succ]\rm 
\labeldef{mcs0-guar-knows-succ}
Firstly, thread $i$ can modify its $\knowssucc$ only at the initialisation phase (Line 1 of $acquire$ in \reffig{mcs-0-code}) where $i$ is not in the queue. Moreover, the initialised $\knowssucc$ value must be false.

Secondly, if $i$ modifies the $\knowssucc$ of some other thread $h$, then this $h$ must be the predecessor of $i$, and $i$ can only modify $\knowssucc\ h$ from false to true.
\end{definition}

RG reasoning does not allow us to specify that $\knowssucci$ is modified \emph{by its successor} in mcs0-rely-knows-succ (Definition~\ref{def:mcs0-rely-knows-succ}).
This is because the essence of RG reasoning is to abstract all other thread identities into the notion of a single \emph{environment}.
Nevertheless, the precise identities related to predecessors and successors can be captured in the guarantee relation mcs0-guar-knows-succ.

\begin{definition}[mcs0-guar-head]\rm
If $i$ does not know its successor's identity, then $i$ will not leave the queue (i.e.\ if $i$ has $j$ as the successor and $\lnot \knowssucci$, then $j$ remains the successor of $i$).
\end{definition}

Finally, the overall rely relation ($mcs0{\delim}rely$) and guarantee relation ($mcs0{\delim}guar$) are defined as the intersections of the relevant clauses described above; see our source files for the full definitions.

\subsubsection{RG Theorems}

The correctness proof of MCS-0 follows the same pattern as that of the Abstract Queue Lock in \refsec{qlock-abstract-top-level}.
In particular, we first verify the annotated code in \reffig{mcs-0-code} line-by-line.
For certain instructions, such as the swap operation in \acquire, the proof-obligations of `maintaining the invariant' and `stability' require longer and more sophisticated reasoning.
Nevertheless, it was precisely through addressing these proof details, together with using Nitpick to uncover counterexamples, that the invariants, rely relations, and guarantee relations were iteratively refined.
Once the larger lemmas had been established, we were able to discharge most of the remaining proof obligations using simple proof commands or 
proofs generated by Sledgehammers.

The top-level RG sentence and its proof are structured identically to that of \refthm{qlock-global}.

\begin{theorem}[mcs0-global]\rm
\labelthm{mcs0-global}
A system using MCS-0 achieves mutual exclusion and the FIFO property.
\end{theorem}

\begin{proof}
This statement is implied by the global parallel RG sentence of the theorem \emph{mcs0-global} in \emph{MCS\_0.thy}, which shows that MCS-0 implements the Abstract Queue Lock, and hence satisfies mutual exclusion and the FIFO property.

We first apply the \textsc{ParN} rule, most of whose generated subgoals can be discharged easily in Isabelle/HOL. 
The correctness of the body of the loops is given by the annotated code of \acquire\ and \release\ as shown in \reffig{mcs-0-code}.

A key subgoal of the parallel composition -- that the guarantee of $i$ implies the rely of $j$ -- required a considerably complex proof.
This is due to the peculiar interference on the $\knowssucc$ variable, which can only be modified by the successor, rather than by the environment in general.
This type of interference could not be captured by the $for{\delim}others$ pattern (\refdef{for-others}), and so required careful fine-tuning during proof-development.
\end{proof}


\newcommand{\atheadi}{\underline{at{\delim}head}}
\newcommand{\nextPredNone}{\underline{next{\delim}pred{\delim}none}}
\newcommand{\succNullSome}{\underline{succ{\delim}null{\delim}some}}
\newcommand{\succNextLink}{\underline{succ{\delim}next{\delim}link}}
\newcommand{\casIf}{\underline{cas{\delim}if}}
\newcommand{\hasSucc}{\underline{has{\delim}succ}}
\newcommand{\knowsSucc}{\underline{knows{\delim}succ}}

\subsection{Concrete MCS}
\labelsec{mcs-2}

Building on the intermediate abstraction MCS-0 (\refsec{mcs-0}), we now present a concrete version of MCS, which we term MCS-2.\footnote{In fact, we first verified another intermediate version (MCS-1) that is very similar to MCS-2, but with the heap abstracted away. We omit this version due to its similarity to MCS-2.}
The code is shown in \reffig{mcs-2}.
The code of MCS-2 is obtained by systematically expanding the code of MCS-0 (\reffig{mcs-0-code}).
MCS-2 is an equivalent formulation of the original MCS code (\reffig{mcs-code}), which we justify in due course. 

\paragraph{State}
The types and variables of the MCS-2 state are summarised by the graph in \reffig{mcs2-types}.

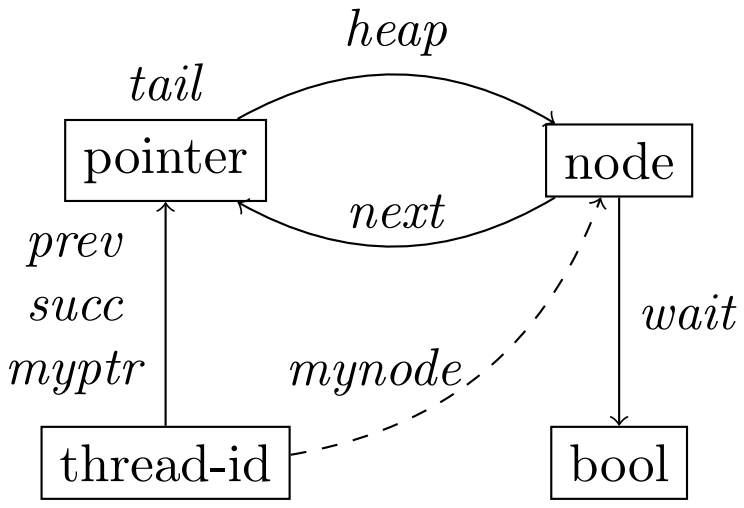
\begin{figure}[t]
\centering
\begin{tikzpicture}[
    every node/.style = {rectangle},
    every edge/.style = {draw, ->} ]
  \node (p) [draw, "$tail$"] at (0, 2) {pointer};
  \node (t) [draw] at (0, 0) {thread-id};
  \node (n) [draw] at (3, 2) {node};
  \node (b) [draw] at (3, 0) {bool};
  \path (t) edge node [align=center, left]
            {$prev$\\ $succ$\\ $myptr$} (p);
  \draw (p) edge[bend left, "$heap$" above] (n);
  \draw (n) edge[bend left, "$next$" above] (p);
  \draw (t) edge[dashed, bend right, "$mynode$" left] (n);
  \draw (n) edge["$wait$" right] (b);
\end{tikzpicture}
\caption{Types and variables of the MCS-2 state}
\labelfig{mcs2-types}
\end{figure}

Memory-addresses have type $addr$, which is made a synonym of $nat$. 
The type $pointer$ is either $Null$ or $Ptr\ addr$.
Since all pointers in MCS are pointers to $node$s,
we model the $heap$ as a function from $pointer$ to $node$.

A node consists of a Boolean flag $wait$, and a pointer $\nextnode$ that points to the node of the thread's successor.

The key variable of the lock is the global $tail$, which points to the node used by the last thread in the queue. 
Each thread employs the local variables 
$prev$ (used in \acquire\ to reference the predecessor's node), 
$succ$ (used in \release\ to reference the successor's node), and 
$myptr$ (referencing the thread's own node). 
Finally, we keep track of the conceptual queue as the auxiliary variable $\auxqueue$, and we use $\casResult$ to model the CAS-instruction.

We also make frequent use of the following abbreviation.

\begin{definition}[mynode]\rm
The function `$mynode$' (of type `$thread{\delim}id \Rightarrow node$')
is defined as: \[ mynode\ i \deq heap\ (myptr\ i) .\]
\end{definition}

As we use the specification of MCS-0 to guide the development of the specification of MCS-2, we employ the following correspondences:
\begin{center}
  \begin{tabular}{c|c}
    MCS-0 & MCS-2 \\\hline
    $prev\ i = None$ &
    $prev\ i = Null$ \\
    $prev\ i = Some\ h$ &
    $prev\ i = myptr\ h$ \\
    $wait\ i$ &
    $wait\ (mynode\ i)$ \\
    $\lnot \knowssucci$ &
    $\nextnode\ (mynode\ i) = Null$
  \end{tabular}
\end{center}

\paragraph{Code}
We now explain why the code in \reffig{mcs-2}, which we verify, is equivalent to the original MCS code in \reffig{mcs-code}.



\begin{figure}[p]

\begin{tabular}{ll} 

\begin{tabular}{ll}
  & $acquire() =$ \\
  & $\Assert{ i \notin \auxqueue }$ \\
1 & $myptr[i] \rightarrow wait = True$ \\
  & $\Assert{ i \notin \auxqueue
        \land wait\ (mynode\ i) }$ \\
2 & $myptr[i] \rightarrow \nextnode = Null$ \\
  & $\AssertL{ i \notin \auxqueue
        \land wait\ (mynode\ i) }$ \\
  & \quad $\AssertR { \land \nextnode\ (mynode\ i) = Null }$ \\
3 & $\langle prev[i] = tail; tail = myptr[i];$ \\
  & \quad $\auxqueue = \auxqueue @ [i] \rangle$ \\
  & $\AssertL{ i \in \auxqueue
        \land wait\ (mynode\ i) }$ \\
  & \quad $\AssertR { \land \nextPredNone }$ \\
4 & $\IfThen{prev\ i \neq Null}{}$ \\
5 & \quad $prev[i] \rightarrow \nextnode = myptr[i]$ \\
  & \quad $\AssertL{ i \in \auxqueue \land \nextPredNone }$ \\
  & \qquad $\AssertR{ \land prev\ i \neq Null }$ \\
6 & \quad $\While{wait\ head\ (myptr\ i)}{\Skip}$ \\
  & \quad $\Assert{ at{\delim}head\ i\ \auxqueue }$ \\
7 & \twb{fi}
\end{tabular}


&

\begin{tabular}{cl}
  & $release() =$ \\
  & $\Assert{ \atheadi }$ \\
1 & $succ\ i = \nextnode\ (heap\ (myptr\ i))$ \\
  & $\Assert{ \atheadi \land \succNullSome \land \succNextLink }$ \\
2 & $\casResult = False$ \\
  & $\AssertL{ \atheadi \land \succNullSome \land \succNextLink }$ \\
  & \quad $\AssertR{ \land \lnot \casResult }$ \\
3 & $\IfThen{ succ\ i == Null }{}$ \\
4 & \quad   $\langle \IfThen{ tail == Null }{}$ \\
  & \qquad\ $tail := Null;$ \\
  & \qquad\ $\casResult := True;$ \\
  & \qquad\ $\auxqueue := [] \ \twb{fi} \rangle$ \\
  & \quad   $\AssertL{ \casIf \land \succNullSome }$ \\
  & \qquad  $\AssertR{ \land \succNextLink \land succ\ i = Null }$ \\
5 & \quad   $\IfThen{\lnot \casResult}{}$ \\
($\varphi$)
  & \quad $\AssertL{ \lnot \casResult 
               \land \atheadi
               \land \hasSucc }$ \\
  & \qquad $\AssertR{ \land \succNextLink \land succ\ i = Null }$ \\
6 & \qquad  $succ\ i = \nextnode\ (heap\ (myptr\ i))$ \\
($\psi$)
  & \quad $\AssertL{ \lnot \casResult 
               \land \atheadi
               \land \hasSucc }$ \\
  & \qquad $\AssertR{ \land \succNextLink \land \succNullSome }$ \\
7 & \qquad $\WhileA{succ\ i = Null}$ \\
  & \qquad \quad $\Assert{ \varphi }$ \\
8 & \qquad \quad $succ\ i = \nextnode\ (heap\ (myptr\ i))$ \\
  & \qquad \quad $\Assert{ \psi }$ \\
9 & \qquad \twb{od} \\
  & \qquad $\Assert{ \lnot \casResult \land \atheadi \land \knowsSucc }$ \\
10 & \quad \twb{fi} // for Line 5 \\
11 & \twb{fi} // for Line 3 \\
   & $\AssertL{ (\casResult \land i \notin \auxqueue) \lor }$ \\
   & $\AssertR{ ~(\lnot \casResult \land \atheadi \land \knowsSucc) }$ \\
12 & $\IfThen{\lnot \casResult}$ \\
   & \quad $\Assert{\lnot \casResult \land \atheadi \land \knowsSucc}$ \\
13 & \quad $wait\ (succ\ i) = False$ \\
   & \quad $\Assert{ i \notin \auxqueue }$ \\
14 & \twb{fi} // for Line 12 \\
   & $\Assert{ i \notin \auxqueue }$ \\
\end{tabular}

\end{tabular} 

\caption{Annotated code of MCS-2 (underlined clauses are abbreviations defined in \refsec{mcs2-rg})}
\labelfig{mcs-2}
\end{figure}

We use $\casResult$ as in MCS-0, initialised in Line~1.
The next two lines are the same as in the original code of MCS.
Lines~5--10 in \reffig{mcs-2} model the CAS operation, and correspond to Line 4 in \reffig{mcs-code}.
If the CAS operation returns true, the procedure should terminate; 
accordingly, all remaining instructions in \reffig{mcs-2} are guarded by $\lnot \casResult$, and will run only if CAS returned false.

At last, the remaining lines correspond straightforwardly to the original code.
Lines~11--13 in \reffig{mcs-2} correspond to Lines 7--9 in \reffig{mcs-code}, while
Line 18 corresponds to Line 12.

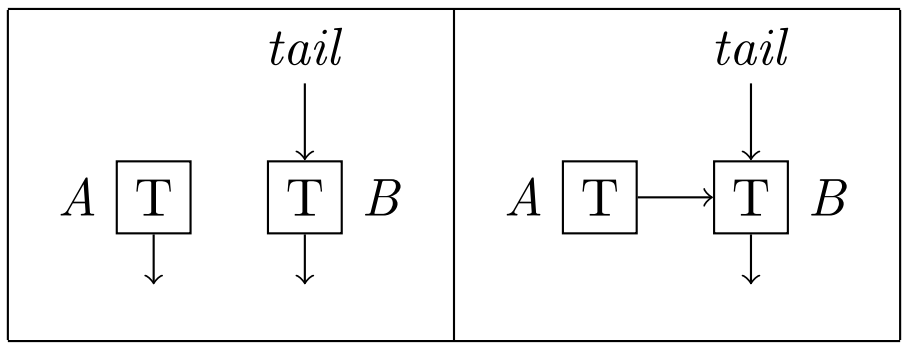
\begin{figure}[t]
\centering
\begin{tabular}{|c|c|}\hline
  \begin{tikzpicture}[ every edge/.style = {draw, ->} ]
    \node (t) at (1,1) {$tail$};
    \node (a) [draw, "$A$" left] at (0,0) {T};
    \node (b) [draw, "$B$" right] at (1,0) {T};
    \node (a0) at (0,-0.7) {};
    \node (b0) at (1,-0.7) {};
    \draw (t) edge (b);
    \draw (a) edge (a0);
    \draw (b) edge (b0);
  \end{tikzpicture}
  &
  \begin{tikzpicture}[ every edge/.style = {draw, ->} ]
    \node (t) at (1,1) {$tail$};
    \node (a) [draw, "$A$" left] at (0,0) {T};
    \node (b) [draw, "$B$" right] at (1,0) {T};
    \node (a0) at (0,-0.7) {};
    \node (b0) at (1,-0.7) {};
    \draw (t) edge (b);
    \draw (a) edge (b);
    \draw (b) edge (b0);
  \end{tikzpicture} \\\hline
\end{tabular}

\caption{Example states of MCS-2}
\labelfig{mcs2-eg}
\end{figure}

\paragraph{Example}
Consider the following state of MCS-2, after
\begin{enumerate}
\item
Thread $A$ invoked and finished \acquire\ when the queue was empty;
\item
Thread $B$ invoked \acquire\ and ran up to Line 6 (before entering the if-block;
\item
Thread $A$ invoked \release.
\end{enumerate}
At this point, the key variables of the state has the following value, corresponding to the LHS of \reffig{mcs2-eg}:
\begin{align*}
  tail &= myptr~B &
  \auxqueue &= [A,B] \\
  prev\ A &= Null &
  \nextnode\ (mynode\ A) &= Null \\
  prev\ B &= myptr\ A &
\end{align*}
Via the CAS operation, Thread $A$ detects that $tail$ does not point to its own node, so it knows that it has a successor. However, as shown by the Null pointer from $A$'s node, Thread $A$ does not yet know the identity of its successor. Subsequently, Thread $A$ is kept spinning on Lines 12 and 13 of \release.

Now, suppose that Thread $B$ proceeds to execute Line 8 of \acquire, setting $\nextnode\ (mynode\ A)$ to $myptr\ B$. This results in the RHS of \reffig{mcs2-eg}, where Thread $A$ knows the identity of its successor, and can exit the spinloop in \release\ and finish the procedure.

\subsubsection{Data-Invariant}

Similar to Section~\ref{sec:mcs-0}, the formal definitions comprising the specification of MCS-2 are listed in Table~\ref{table:compare-mcs}, while below we provide informal explanations.
Among the clauses of MCS-2's invariant, mcs2-inv-prev, mcs2-inv-last, and mcs2-inv-queue are inherited from MCS-0. 
In addition, MCS-2 requires the following three invariant clauses.

\begin{definition}[mcs2-inv-tail]\rm
If the queue is empty, then the $tail$ is Null. 
Otherwise, the $tail$ points to the node used by the last thread in the queue.
\begin{align*}
  tail =&\ \mathrm{if}\   \auxqueue \neq [] \\
        &  \mathrm{then}\ myptr\ (last\ \auxqueue) \\
        &  \mathrm{else}\ Null
\end{align*}
\end{definition}

\begin{definition}[mcs2-inv-next]\rm
Consider the node of every thread $i$ in the queue.
Its $\nextnode$ field either is Null, 
or points to the node of the successor of $i$.
\begin{align*}
  \forall i.\ i \in \auxqueue \longrightarrow\ & 
      (\nextnode\ (mynode\ i) = Null \\
  &\ \lor\ (\exists j.\ \nextnode\ (mynode\ i) = myptr\ j
      \land sublist\ [i,j]\ \auxqueue))
\end{align*}
\end{definition}

\begin{definition}[mcs2-inv-ptr]\rm
Every thread uses a unique, non-Null pointer. 
(Hence the first conjunct, which states that the $myptr$ function is injective.)
\[ inj\ myptr \land (\forall i.\ myptr\ i \neq Null) \]
\end{definition}

The overall invariant, mcs2-invar, is the intersection of the relevant clauses
-- see our source files for details.

\subsubsection{Rely and Guarantee}
\labelsec{mcs-2-rely-guar}

All rely and guarantee clauses of MCS-2 are inherited from MCS-0, after applying the appropriate transformations.
Below, we summarise the clauses, whose formal definitions are listed in Table~\ref{table:compare-mcs}.

We begin with the three clauses that appear in both the rely and guarantee relations:
\begin{itemize}
  \item mcs2-contract-locals-id: The local variables $prev$, $succ$, $\casResult$, and $myptr$ are not affected by the environment.
  \item mcs2-contract-queue: The auxiliary queue is subject to the queue-contract.
  \item mcs2-contract-wait: When the $wait$ flag changes, it is the thread becoming the head of the queue after its predecessor updates its $wait$ flag.
\end{itemize}

\noindent
Next, we consider the clauses that are specific to either the rely relation or the guarantee relation:
\begin{itemize}
\item mcs2-rely-knows-succ, mcs2-rely-head, mcs2-rely-prev
\item mcs2-guar-knows-succ, mcs2-guar-head
\end{itemize}

\noindent
The definition of each clause is given in Table~\ref{table:compare-mcs}.
The overall rely and guarantee are intersections of the relevant clauses
-- see our source files for details.

\subsubsection{RG Theorems}\labelsec{mcs2-rg}

Similar to the previous locks, we establish the correctness of MCS-2 through an RG sentence of a parameterised parallel composition, where each component repeatedly runs \acquire\ and then \release\ (see \reffig{mcs-2} in an infinite loop.
To simplify presentation, we define some abbreviations for clauses that occur at multiple midpoints.

\begin{itemize}
  \item $\atheadi \deq \athead{i}{\auxqueue}$
\item
$\nextPredNone$: The predecessor's next node is Null.
\begin{align*}
  \predsat\ &\auxqueue\ \big( \lambda\ h. \\
  &\nextnode\ (heap\ (myptr\ h)) = Null \big) 
\end{align*}
\item
$\succNullSome$: The $succ$ variable is either Null or the successor's pointer.
\begin{align*}
   &succ\ i = Null \ \lor\ 
  (\forall j.\ succ\ i = myptr\ j \rightarrow
    sublist\ [i,j]\ \auxqueue)
\end{align*}
\item
$\succNextLink$: If the $succ$ variable is not Null, then it must point to the $\nextnode$.
\[ succ\ i \neq Null \rightarrow succ\ i = \nextnode\ (mynode\ i) \]
\item
$\casIf$: If $\casResult$ is true, then $i$ is not in the queue; 
otherwise, $i$ is at the head and has a successor.
\item
$\hasSucc \deq \exists j.\ sublist\ [i,j]\ \auxqueue$
\item
$\knowsSucc$: The $succ$ field is not Null, and stores the pointer to the $\nextnode$ field of the thread's own node:
$  succ\ i \neq Null \land
   succ\ i = \nextnode\ (mynode\ i) $.
\end{itemize}


The annotated code of \acquire\ and \release\ is shown in \reffig{mcs-2}. 
The top-level RG sentence and its proof are structured identically to those of \refthm{qlock-global} and \refthm{mcs0-global},
following similar proof patterns described in \refsec{qlock-abstract-top-level}.

\begin{theorem}[mcs2-global]\rm
\labelthm{mcs2-global}
A system using MCS-2 satisfies mutual exclusion and FIFO.
\end{theorem}

\begin{proof}
This is implied by the global parallel RG sentence of the theorem \emph{mcs2-global} in \emph{MCS\_2.thy}.

The correctness of the loops' body is given by the annotated code of \acquire\ and \release\ as shown in \reffig{mcs-2},
with the annotations providing the midpoints for applying the \textsc{Seq} rule.
The proof that the guarantee of $i$ implies the rely of $j$ is also non-trivial, but follows a similar structure of the corresponding subgoal in MCS-0 (see \refthm{mcs0-global}).
Meanwhile, other proof-obligations can be discharged efficiently in Isabelle/HOL.
\end{proof}


\section{Conclusion}\labelsect{conclusion}

We have presented an extension of the rely-guarantee library in Isabelle/HOL, with the source files freely available \cite{AFP-entry,AFP-entry-2}.
By verifying both high-level specifications (\refsect{abstract-queue-lock}) and realistic implementations (Sections~\ref{sec:ticket-lock} to~\ref{sec:mcs-lock}), we demonstrated the practicality and usability of the framework.

This extension includes support for RG to be written in familiar syntactic forms, and specifies a global parallel composition operator with global specification components.
Commands in the language can be annotated with assertions, enabling the construction of structured command representations with preconditions, postconditions, and intermediate states.
Additionally, common invariants can be separately reasoned about using this framework, instead of repeating this in the four specification components.
Novel proof tactics improve readability of proofs, while also providing stronger support for specification development and automated theorem proving.

We have applied the extended RG library to verify a collection of lock algorithms, including the Abstract Queue Lock, Ticket Lock, Circular Buffer Lock, and MCS Lock.
In each case, we reason directly about individual lines of code, using the assertion-annotations and the improved basic syntax structure.
Our verification shows that all three implementations preserve their correctness properties under the scenarios captured by their specification components.

Previously, we have verified an implementation of a CLH lock~\cite{CLH-seL4-verif-24} using an earlier and more rudimentary form of the proof support presented in this paper.
For future work, we plan to apply our extended RG library systematically to more case-studies, such as the K42 variant of the MCS Lock, and OpenBSD's new lock and networking buffer.
We also plan to further improve the library, such as adding support for weak-memory analysis or liveness-property specification.

\paragraph{Acknowledgement}
This work was funded by the Department of Defence, and administered through the Advanced Strategic Capabilities Accelerator.

\bibliographystyle{alphaurl-init} 
\bibliography{refs-vstte-journal}

\end{document}